\pdfoutput=1
\documentclass[preprint,3p,authoryear]{elsarticle}

\usepackage{iftex}
\ifPDFTeX
  \usepackage[T1]{fontenc}
  \usepackage[utf8]{inputenc}
\fi
\usepackage{lmodern}
\usepackage{amsmath,amssymb,amsthm,booktabs,graphicx,array,caption,adjustbox}
\usepackage[hidelinks]{hyperref}
\usepackage{xurl}
\usepackage{lineno}
\usepackage{placeins}
\graphicspath{{figures/}}
\ifPDFTeX
  \DeclareUnicodeCharacter{2212}{\ensuremath{-}}
  \DeclareUnicodeCharacter{00D7}{\ensuremath{\times}}
  \DeclareUnicodeCharacter{00B2}{\textsuperscript{2}}
\fi

\makeatletter
\gdef\emailauthor#1#2{\stepcounter{ead}%
  \g@addto@macro\@elseads{\raggedright\let\corref\@gobble\eadsep\texttt{#1}\def\eadsep{\unskip,\space}}}
\def\ps@pprintTitle{%
  \let\@oddhead\@empty\let\@evenhead\@empty
  \def\@oddfoot{}\let\@evenfoot\@oddfoot}
\makeatother

\usepackage{pdfpages}
\begin{document}

\begin{frontmatter}

\title{Supply losses and fuel costs move different margins of Nordic zonal price gaps}

\author[uit]{My Thi Diem Phan\corref{cor1}}
\ead{diemmyphan@outlook.com}
\author[uit]{Hoai Phuong Ha}
\author[uio]{Dat Thanh Nguyen}
\address[uit]{Department of Computer Science, UiT The Arctic University of Norway, P.O. Box 6050 Langnes, 9037 Troms{\o}, Norway}
\address[uio]{Faculty of Medicine, University of Oslo, P.O. Box 1078 Blindern, 0316 Oslo, Norway}
\cortext[cor1]{Corresponding author.}

\begin{abstract}
A price gap between two bidding zones can grow because the border binds more often or because prices differ by more when it binds.
The mean absolute gap equals the congested share, the share of hours with differing prices, times their mean gap.
In a shadow-price model of a congested border, a loss of supply in the importing zone raises the share and cannot lower the gap in congested hours, a fuel price scaling both supply curves raises only that gap, and any positive congestion threshold mixes the two.
We test these predictions on Swedish and Norwegian day-ahead prices, 2015-2024.
If the timing of forced nuclear outages in southern Sweden is as good as random given controls, each gigawatt raises the SE3-SE2 congested share by 8.5 (s.e. 1.6) percentage points and the absolute gap by 6.43 (1.80) EUR/MWh.
The Ringhals 1 and 2 closures account for about a third of the rise in that share up to mid-2021 (37\,\%, 95\,\% interval 15-56\,\%).
Within months, the gap in congested hours moves with gas, while the share shows no detectable response, although this test has little power for the share.
In the hydro-based Norwegian zones NO2 and NO4, where prices already differed in most hours, the rise came mostly through the gap in congested hours, consistent with the saturation prediction.
Because the margins multiply, about four fifths of the rise in the SE2-SE3 congestion rent from pre-2019 margins to 2021-2023 came from both rising together.
\end{abstract}

\begin{keyword}
Electricity markets \sep Zonal pricing \sep Transmission congestion \sep Nuclear outages \sep Congestion rent \sep Nordic market
\JEL L94 \sep Q41 \sep Q48 \sep D47
\end{keyword}

\end{frontmatter}

\section{Introduction}
\label{sec:intro}
\begin{figure}[!tbp]
\centering
\includegraphics[width=\textwidth,height=0.72\textheight,keepaspectratio]{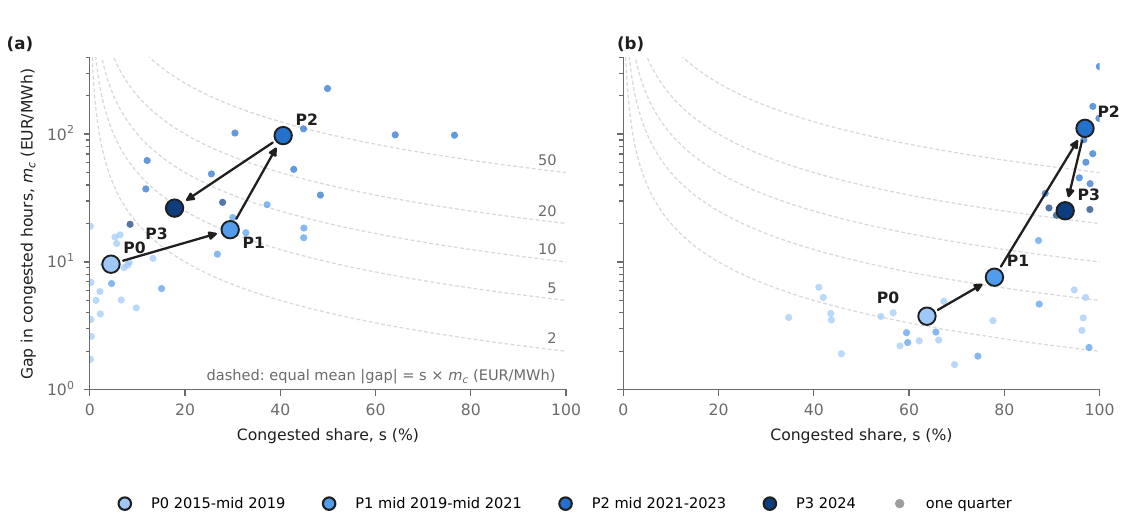}
\caption{The two margins of the north-south price gap, by quarter, 2015Q1-2024Q3. (a) SE3-SE2. (b) NO2-NO4. Each small dot is one quarter, placed by its congested share $s$ (horizontal axis) and its gap in congested hours $m_c$, the mean absolute price gap in those hours (vertical axis, log scale). Large dots are period means, and arrows join consecutive periods. Dashed curves join points with the same mean absolute gap $s \times m_c$, labelled in EUR/MWh. An hour is congested when the absolute price gap exceeds $c_0 = 0.005$~EUR/MWh. Periods are quarters in local time, P0 2015Q1-2019Q2, P1 2019Q3-2021Q2, P2 2021Q3-2023Q4 and P3 2024Q1-Q3. Data from ENTSO-E day-ahead prices.}
\label{fig:margins}
\end{figure}

The Nordic day-ahead market splits Norway and Sweden into bidding zones, and from mid-2021 these zones drifted far apart in price.
Sweden has four zones, numbered SE1 to SE4 from north to south, and Norway has five, of which NO2 lies in the south-west and NO4 in the north (Figure~S1).
Between mid-2021 and September 2024 the mean day-ahead price was 77.15~EUR/MWh in SE3 against 45.65~EUR/MWh in SE2, and 116.50~EUR/MWh in NO2 against 29.35~EUR/MWh in NO4.
Co-movement with German prices diverged in Sweden in 2020 and in Norway in 2021, and in 2024 the southern zones NO1, NO2, SE3 and SE4 still moved closely with continental prices, while the northern zones NO3, NO4, SE1 and SE2 co-moved only weakly \citep{Phan2026Divergence}.
High southern prices became a policy issue, as the price surge led governments to compensate households, mostly through untargeted price subsidies \citep{Westberg2025}.
In Norway, a majority of respondents in a recent national survey opposed new interconnectors, mainly out of concern about rising electricity prices and national control over energy resources \citep{Kallbekken2026}.
A gap between two zones can grow in two ways.
The border between them can bind in more hours, or the price gap can be larger in each hour in which it binds.
The first margin says how often the north and the south are separate markets, and the second how far apart their prices are in those hours.
Figure~\ref{fig:margins} shows that the two main north-south pairs grew along different margins, and this paper asks which shocks move which of the two.
Here, we split the gap exactly into the two margins, derive from a shadow-price model which shocks should move which margin, and test the predictions with forced nuclear outages in southern Sweden and with daily gas prices.
The hydro-based Norwegian zones, where the border between NO2 and NO4 was congested in most hours, give a second market with a different supply mix in which to check the predictions.

The question is hard to answer from the time series alone, because several large changes reached the market within a few years.
Ringhals~2 and Ringhals~1 in SE3 closed at the end of 2019 and at the end of 2020, removing nuclear capacity south of the SE2-SE3 border, the main Swedish bottleneck.
The NordLink cable from NO2 to Germany entered the market in December 2020, and North Sea Link from NO2 to Great Britain followed in October 2021.
The gas crisis then raised prices across Europe \citep{Fabra2023}, while water conditions in Norwegian reservoirs varied from year to year.
Because these changes overlap in time, a comparison of periods cannot tell them apart.

Earlier studies have examined several of these forces one at a time.
Unplanned Swedish nuclear outages raise price levels in Sweden and its neighbours \citep{Lundin2026}, and the owners of jointly owned Swedish plants time their maintenance strategically \citep{Lundin2021}.
In California, \citet{DavisHausman2016} show that the closure of the San Onofre nuclear plant split prices within the state, and French nuclear outages affected German and Austrian prices through cross-border trade \citep{Rinne2019}.
NordLink raised average prices in NO2 and more than doubled their sensitivity to European gas prices \citep{Bjorndal2026}, and the 2011 split of Sweden into four zones raised prices in all zones, most in the south \citep{Loiacono2025}.
Other studies separate how often zonal prices differ from how much they differ.
Studies of Texas and Italy model the occurrence of congestion and the size of the price difference in separate equations \citep{Woo2011,Ardian2018}.
\citet{Marckhoff2009} report the frequency and size of the differences between Nordic area prices and the system price separately, but descriptively, for 2001-2006.
Several empirical studies count a period as congested whenever zonal prices differ \citep{Woo2011,Figueiredo2015,HosseiniImani2024}, while some use a positive cut-off, such as 5~dollars per MWh in Ontario \citep{BenAmor2014}.
Where both margins are studied, the probability of a price gap and its size are estimated in separate equations, linked at most by a statistical sample-selection term \citep{Woo2011}, and none of these studies derives both margins from a common model of supply.
To our knowledge, no earlier study splits the gap between zones into these two parts with an exact identity, derives from a model of supply how each part responds to quantity and fuel shocks, and tests these responses with forced outages as a quantity shock.

Our first contribution is to write the mean absolute price gap between two zones as the share of congested hours, in which the two prices differ by more than 0.005~EUR/MWh, times the mean gap in those hours, plus a remainder that cannot exceed this threshold.
We call the congested share $s$ the frequency margin and the gap in congested hours $m_c$ the cost margin, where cost means the price gap in congested hours and not a welfare cost, and in the results we report them as the congested share and the gap in congested hours.
Second, we derive a shadow-price model of a border with limited capacity that gives the response of both margins, building on the decomposition of \citet{McDonald1980}.
The model predicts that a loss of supply in the importing zone raises the frequency margin and cannot lower the cost margin, that a fuel price that scales both supply curves leaves the frequency margin unchanged, and that any positive threshold for congestion makes the measured share mix the two margins.
Third, we test these predictions with hourly variation in forced nuclear unavailability in SE3, with an event comparison of 94 forced outages and with daily gas prices within months.
We use the pair NO2-NO4, where the congested share is near its ceiling, as a contrast in a hydro system without a quasi-random quantity shock, and we express the two margins in money through the congestion rent on the SE2-SE3 border and the exposure of SE3 load.
The identity needs only zonal prices and holds in any zonal market, while the shadow-price reading of each margin applies where zones are coupled through net transfer capacities, as in the Nordic market before October 2024.

We find that each GW of forced outage widens the SE3-SE2 gap by 6.43 (1.80)~EUR/MWh and raises the congested share by 8.5 (1.6) percentage points, with standard errors in parentheses here and below, under the assumption that forced-outage timing is as good as random given the controls.
Applied along the model curve to the capacity missing after the Ringhals closures, these effects account for about a third of the rise in the congested share up to mid-2021 (37\,\%, 95\,\% interval 15-56\,\%).
For the gap they account for 45\,\% or 88\,\% of the rise, depending on whether the shift of the flow is set by the share effect or by the gap effect (Section~\ref{sec:outages}).
Within months, the gap in congested hours moves with gas roughly in step with the price level, while the congested share shows no detectable response, in a test with little power for the share.
Between NO2 and NO4, prices already differed in 64\,\% of hours before mid-2019, and the rise of their gap after 2020 came mostly through the gap in congested hours.
In money, the SE2-SE3 congestion rent rose first through the congested share and then through the gap in congested hours, and about four fifths of its rise into the 2021-2023 crisis came from the two margins rising together.
Section~\ref{sec:framework} sets out the framework, Section~\ref{sec:data} the data and design, Sections~\ref{sec:outages}-\ref{sec:norway} the results, and Section~\ref{sec:discussion} discusses them.

\section{Framework}
\label{sec:framework}

\subsection{An accounting identity for the price gap}
\label{sec:identity}
For two zones and a period of hours, let $s$ be the share of hours in which the absolute price gap $|\Delta p|$ exceeds a threshold $c$.
Let $m_c$ be the mean absolute gap in those hours and $m_n$ the mean in the remaining hours.
The mean absolute gap of the period then equals
\begin{equation}
\overline{|\Delta p|} = s\, m_c + (1-s)\, m_n, \qquad 0 \le (1-s)\, m_n \le c .
\label{eq:identity}
\end{equation}
The first term is the product of the frequency margin $s$ and the cost margin $m_c$, and the second is a remainder from hours with a gap at or below $c$.
We set $c = c_0 = 0.005$~EUR/MWh, so that on the 0.01~EUR/MWh price grid every non-zero gap counts as congested.
In the analysis sample the remainder is zero, while in the quarters after the sample, with 15-minute prices averaged to hours, it is at most $8.4 \times 10^{-5}$~EUR/MWh.
We use this identity and a linear model for each margin rather than a selection model as in \citet{Woo2011}, because the identity is exact and needs no assumption on the distribution of the latent gap.
A Tobit model of the gap serves as a check (Section~\ref{sec:outages}).

\subsection{A shadow-price model of a congested border}
\label{sec:model}
\begin{figure}[!tbp]
\centering
\includegraphics[width=\textwidth,height=0.72\textheight,keepaspectratio]{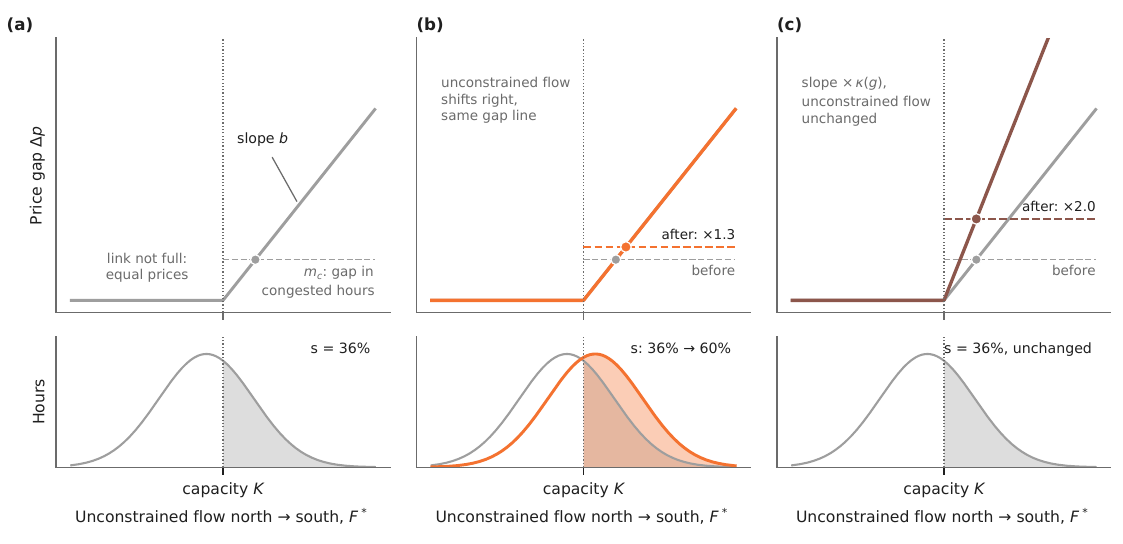}
\caption{The shadow-price framework. The top row shows the gap line, the price gap $\Delta p$ as a function of the unconstrained flow from North to South $F^{*}$, which is zero up to the capacity $K$ and rises with slope $b$ above it. Dashed lines mark the mean gap in congested hours $m_c$. Bottom row, the distribution of $F^{*}$ over hours, with the congested share $s$ shaded. (a) The baseline. (b) A forced outage in the South shifts the distribution of $F^{*}$ to the right along the same gap line, so $s$ rises and, for the normal flow drawn here, $m_c$ rises too. (c) A gas price shock that scales both supply curves (Assumption~\ref{ass:gas}) steepens the gap line and leaves the distribution of $F^{*}$ unchanged, so $m_c$ rises and $s$ stays the same. The parameters are illustrative and not estimated.}
\label{fig:framework}
\end{figure}

To predict which shock moves which margin, we use a shadow-price model of one congested border.
The full model, with proofs, is in \ref{app:framework}, and Figure~\ref{fig:framework} shows its logic.
Two zones, South and North, are joined by one link with capacity $K$ from North to South ($K^{+}$ in \ref{app:framework}, where the reverse limit $K^{-}$ is also modelled).
Around the operating point each zone has a linear inverse residual supply, with slope $b_S$ in the South and $b_N$ in the North (Assumption~\ref{ass:linear}).
Let $F^{*}$ be the unconstrained flow, which would equalise the two prices, and $b = b_S + b_N$.
Market coupling caps the flow at the capacity, so that the gap is
\begin{equation}
\Delta p = b\,(F^{*} - K)^{+},
\label{eq:shadow_main}
\end{equation}
which is the shadow price of the binding capacity (Lemma~\ref{lem:shadow}).
The gap is zero whenever the link is not full, and when the link is full it equals the slope $b$ times the amount by which the unconstrained flow exceeds the capacity.
This is the payoff of a call option on $F^{*}$ with the capacity as strike, so a shock that moves $F^{*}$ changes how often the option pays and how much, while a shock that scales $b$ changes only how much (\ref{app:framework}).
The predictions below hold whenever the hour-to-hour variation of $F^{*}$ has a log-concave density, a class that includes the normal (Assumption~\ref{ass:dist}), and those about the share and about gas do not need linear supply (\ref{app:extensions}).
If $F^{*}$ is normal with mean $\mu$ and standard deviation $\sigma$, the congested share is $s = \Phi(z)$ with $z = (\mu-K)/\sigma$, and $m_c = b\sigma\,(z+\lambda(z))$, where $\lambda$ is the inverse Mills ratio (Proposition~\ref{prop:tobit}, Corollary~\ref{cor:normal}).
This is a framework that organises predictions, not a new method, and the identity in Eq.~\eqref{eq:identity} does not depend on it.

The model gives three predictions, of which Sections~\ref{sec:outages} and \ref{sec:gas} test the first two and Section~\ref{sec:measure} uses the third.
First, a forced outage of $x$~GW in the South raises the unconstrained flow, which raises the share and, for a log-concave flow, raises the mean gap in congested hours or leaves it unchanged (Assumption~\ref{ass:outage}, Proposition~\ref{prop:outage}).
The effect on the share is largest when the border is close to binding, and the effect on the mean absolute gap over all hours is proportional to the share (Proposition~\ref{prop:mm}).
Second, suppose that the gas price $g$ scales the residual supply curves of both zones by the same factor $\kappa(g)$ (Assumption~\ref{ass:gas}).
Then $\kappa$ cancels from $F^{*}$, so the share does not move with gas, and the mean gap in congested hours moves in proportion to the price level, which leaves its ratio to $\bar p_c$, the mean price of the two zones in congested hours, unchanged (Proposition~\ref{prop:gas}).
The prediction holds only jointly with the assumption that gas is exogenous to the unconstrained flow, which trade with an outside market can break (\ref{app:extensions}).
Third, a positive threshold $c$ makes the measured share depend on the slope $b$, so that a fixed threshold of a few EUR/MWh mixes the two margins (Proposition~\ref{prop:threshold}).
This is why we use $c_0$, and Section~\ref{sec:measure} shows how much the measured shares depend on the threshold.

Three further results guide the reading of capacity, of the Norwegian pair and of the period after October 2024.
A change of capacity acts like a quantity shock of the opposite sign, and each unit of capacity lowers the expected gap by the slope times the share (Corollary~\ref{cor:capacity}).
When a border is congested in almost every hour, a shock can move the gap mainly through the cost margin (Corollary~\ref{cor:saturation}).
NO2 and NO4 share no border, so their gap is a sum of shadow prices on the borders along any path between them (Lemma~\ref{lem:network}).
Under flow-based market coupling, which started in the Nordic market on 30 October 2024, a non-zero gap is a weighted sum of shadow prices on network elements and no longer marks a binding border, so we only describe that period.

\section{Data, congestion measure and design}
\label{sec:data}

\subsection{Data}
\label{sec:datasources}
We use hourly day-ahead prices for the five Norwegian and four Swedish bidding zones and their neighbours from the Transparency Platform of the European Network of Transmission System Operators for Electricity (ENTSO-E) \citep{ENTSOE_TP}, where they are published under Commission Regulation (EU) No 543/2013 \citep{EU5432013}.
Prices in 15-minute steps, published for the Norwegian zones from 20 February 2025 and for all zones from 1 October 2025, are averaged to hourly values, and they enter only the description of the flow-based period.
The analysis sample runs from 1 January 2015 to 29 October 2024, the day before the start of flow-based market coupling \citep{SvK_FlowBased2024}.
Table~S1 lists every dataset with its provider, terms, period and resolution, and Supplementary Section~S1.1 gives the details.

The outage data come from the unavailability reports that plant owners publish under Regulation (EU) No 1227/2011 on wholesale energy market integrity and transparency (REMIT) \citep{REMIT2011}.
We combine the reactor-level and generator-level reports into one hourly series of unavailable capacity per reactor, keep forced and planned outages apart and sum each over the SE3 reactors.
Planned unavailability enters as a control, because planned maintenance is timed around expected market conditions \citep{Lundin2021}.
Day-ahead wind forecasts for SE1-SE4 come from ENTSO-E, and daily mean, minimum and maximum temperatures for the same zones come from the Open-Meteo historical weather service \citep{OpenMeteo}.
The monthly gas price is the World Bank series for natural gas in Europe \citep{WorldBank_PinkSheet}, converted to EUR/MWh with the exchange rate of the European Central Bank \citep{ECB_fx}.
The daily gas price is the close of the front-month contract at the Dutch Title Transfer Facility (TTF) from December 2017, taken from Yahoo Finance \citep{YahooTTF}.
Weekly reservoir filling comes from the Norwegian Water Resources and Energy Directorate (NVE) \citep{NVE_magasin}.
Reservoir stored energy for the Swedish zones, scheduled exchanges from 2018 and hourly actual total load by zone come from ENTSO-E.

\subsection{Congestion measured from prices}
\label{sec:measure}
We measure congestion from prices alone, with the threshold $c_0$ of Section~\ref{sec:identity}, and the sign of the gap gives the direction.
We name a pair of zones south first, as in SE3-SE2 and NO2-NO4, and a border in the direction of its main flow, as in SE2-SE3.
We group quarters, in local time, into five periods, namely P0 (2015Q1-2019Q2), P1 (2019Q3-2021Q2), P2 (2021Q3-2023Q4), P3 (2024Q1-Q3) and the flow-based period P4 from 2025.
Figure~S2 shows both margins and the gas price by quarter for the two main pairs, with the main structural events marked.
Table~\ref{tab:periods} reports the congested share by period for the two main pairs and three secondary pairs.
On SE3-SE2 the share rose from 4.5\,\% in P0 to 29.5\,\% in P1 and 40.7\,\% in P2, and fell to 17.8\,\% in P3.
On NO2-NO4 it was already 63.7\,\% in P0 and reached 96.9\,\% in P2.

We validate the price rule against scheduled exchange at offered capacity on the seven north-south borders listed in Supplementary Section~S1.2.
Of the hours with a price gap, the line is at capacity in 100\,\% on SE2-SE3, in 99.9\,\% on SE1-SE2 and in 85-99\,\% on the Norwegian borders, lowest on NO3-NO1 and NO3-NO5, whose capacity data are unusable (Figure~S3).
We keep this price-based definition on every border, so that on the Norwegian borders a congested hour is an hour with a price gap, which is not always an hour with a full line.
Table~S2 gives the zone prices and the shares on every border in the two periods of Figure~S1.
It also shows that a threshold of 5~EUR/MWh would cut the P0 share of SE3-SE2 from 4.5\,\% to 2.3\,\% and that of NO2-NO4 to 15.7\,\%, which illustrates how much a fixed threshold changes the measured share (Proposition~\ref{prop:threshold}).

\begin{table}[!tbp]
\centering
\small
\caption{Congested share by period, in \%, as the mean of quarterly shares of hours with an absolute price gap above $c_0 = 0.005$~EUR/MWh. P0 2015Q1-2019Q2, P1 2019Q3-2021Q2, P2 2021Q3-2023Q4, P3 2024Q1-Q3, and P4 2025Q1 to 11 November 2026 under flow-based market coupling (Section~\ref{sec:model}). Quarters in local time. The transition quarter 2024Q4 is left out. Data from ENTSO-E day-ahead prices.}
\label{tab:periods}
\begin{adjustbox}{max width=\textwidth}
\begin{tabular}{lrrrrr}
\toprule
Pair & P0 & P1 & P2 & P3 & P4 \\
\midrule
SE3-SE2 & 4.5 & 29.5 & 40.7 & 17.8 & 96.3 \\
NO2-NO4 & 63.7 & 77.9 & 96.9 & 92.8 & 99.0 \\
NO1-NO3 & 45.5 & 71.5 & 90.9 & 75.1 & 98.7 \\
NO2-NO5 & 11.2 & 11.4 & 27.1 & 49.5 & 96.8 \\
SE4-SE3 & 10.2 & 30.0 & 28.0 & 32.9 & 95.8 \\
\bottomrule
\end{tabular}
\end{adjustbox}

\end{table}

\subsection{Empirical design}
\label{sec:design}
Our main estimates come from hourly regressions on the sample from 2015 to 29 October 2024.
The outcome is either the absolute SE3-SE2 gap in EUR/MWh or an indicator of a congested hour scaled to 100, so that the second regression is a linear probability model of the congested share in percentage points.
The regressor is forced unavailable nuclear capacity in SE3 in GW.
Day-ahead prices are set around noon for the next day, so each outage counts only from the first delivery day it could affect.
The preferred specification, column (4) of Table~\ref{tab:reggap}, controls for day-ahead wind forecasts in SE1-SE4, daily mean, minimum and maximum temperature in SE1-SE4 and planned unavailability in GW.
It also includes fixed effects for the hour of the day, the day of the week and the month of the sample, so the estimate rests on variation in outages within a month.
Standard errors are clustered by month of the sample, with Newey-West errors \citep{Lazarus2018} as a check.

The identifying assumption is that forced-outage timing is as good as random given hour, day-of-week and month-of-sample effects and these controls.
Forced outages arise from equipment failures and safety trips rather than from market decisions, and Supplementary Section~S1.3 tests the assumption against weather and against a rise in congestion before the start of outages (Figure~S4).
For an event comparison we define 94 outage events, each a forced loss of at least 400~MW at one reactor for at least 24 hours, for which baseline hours before or after the event allow a change to be computed (Table~S3).

To relate the outage effects to the Ringhals closures, we remove the closed capacity along the model curve rather than by multiplying the per-GW effect by it, because the mean gap is convex in the unconstrained flow and a linear extrapolation can imply a negative gap without the closures (\ref{app:framework}).
Each month gets a normal unconstrained flow that matches its congested share and its mean gap in congested hours, with a spread that is fixed and a slope that varies by month.
The outage effect on each outcome sets the shift of the flow per GW, and the closed capacity of the month, 0.90~GW on average in P1 of the combined 1.785~GW of Ringhals~2 (closed at the end of 2019) and Ringhals~1 (closed at the end of 2020), gives the share and the mean gap without the closures.
The primary version lets the outage effect differ by period, and a version with one constant effect is reported beside it.
The calculation assumes that a permanent closure affects the gap like a forced outage of the same size and ignores longer-run responses in hydro scheduling, trade, demand and investment.

For the gas prediction we use only movements in gas within a month, because monthly gas moves with season, demand and reservoirs.
We regress the daily congested share, $\ln(m_c/\bar p_c)$, $\ln m_c$ and $\ln \bar p_c$ on the log of the daily TTF close, with month-of-sample and day-of-week fixed effects and reservoir and temperature controls.
The daily fits cover December 2017 to October 2024, because the daily TTF series starts in December 2017.

\section{Forced outages raise the share and the gap}
\label{sec:outages}

\begin{figure}[!tbp]
\centering
\includegraphics[width=\textwidth,height=0.72\textheight,keepaspectratio]{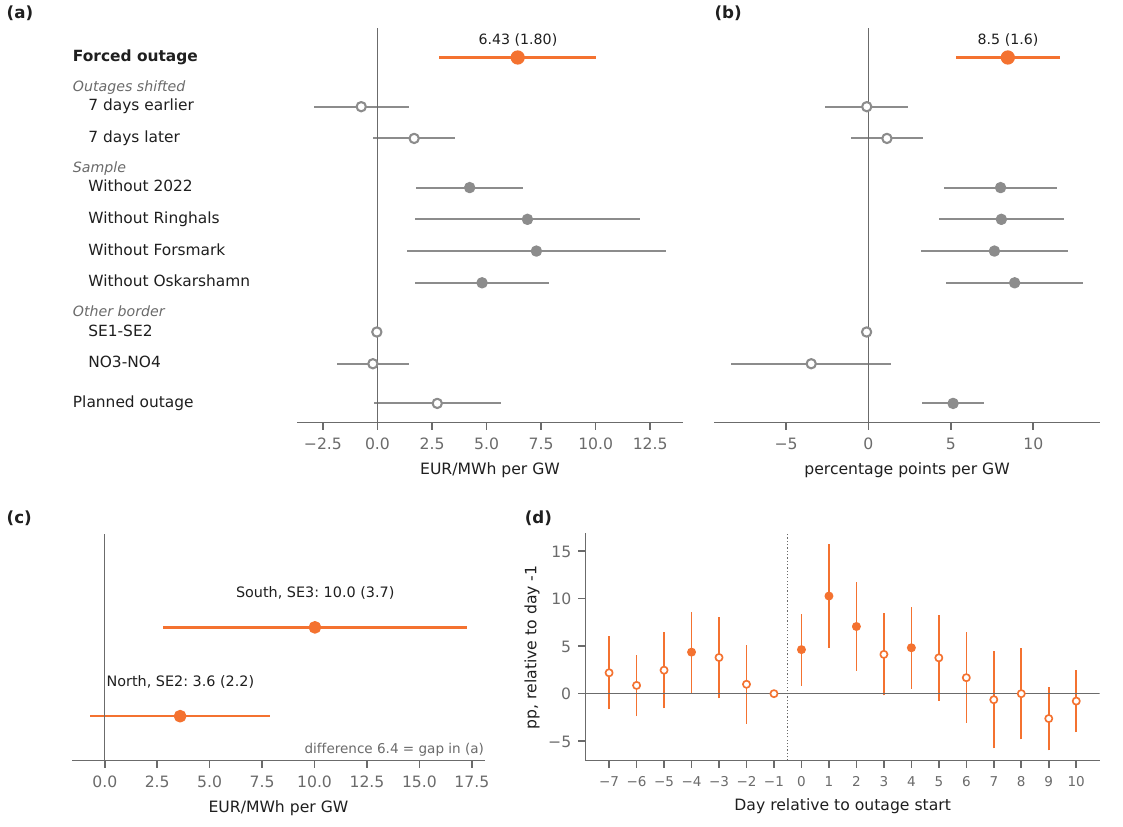}
\caption{Forced SE3 nuclear outages and the SE3-SE2 gap. (a) Effect per GW on the absolute gap, in EUR/MWh. (b) Effect per GW on the congested share, in percentage points. In (a) and (b) the top row is the main estimate (Table~\ref{tab:reggap}, column 4), followed by the outage series shifted seven days earlier or later, the sample without 2022 or without each plant, the same regression for SE1-SE2 and NO3-NO4, and the coefficient on planned unavailability. (c) Effect per GW on the SE3 and SE2 prices, whose difference is the gap effect in (a). (d) Daily event-time profile of the congested share around the start of the 94 outage events, against the day before the start. Bars and lines are 95\,\% intervals from standard errors clustered by month of the sample. In (a), (b) and (d), filled markers mark estimates whose 95\,\% interval excludes zero, and open markers the others. Effects assume that forced-outage timing is as good as random given the controls of Section~\ref{sec:design}. Hourly data, 1 January 2015 to 29 October 2024.}
\label{fig:outages}
\end{figure}

Table~\ref{tab:reggap} and Figure~\ref{fig:outages} report the hourly regressions of the gap and the congested share on forced outages.
Each GW of forced outage widens the absolute SE3-SE2 gap by 6.43 (1.80)~EUR/MWh (Table~\ref{tab:reggap}) and raises the congested share by 8.5 (1.6) percentage points (Figure~\ref{fig:outages}b).
These estimates are effects only under the identifying assumption of Section~\ref{sec:design}, which the next paragraphs check.
The full set of coefficients, with the SE3 and SE2 prices as outcomes, is in Table~S4.
A specification close to that of \citet{Lundin2026} gives an effect on the SE3 price level in 2021-2024 of 19.27 (8.56)~EUR/MWh per GW, against his estimate of 16.9~EUR/MWh.

The response of the link is consistent with outages filling the link rather than with the transmission system operator (TSO) cutting its capacity.
Each GW of forced outage changes the capacity offered from SE2 to SE3 by $-19$ (41)~MW, against a mean of 6,321~MW.
On the sample from 2018, each GW raises the scheduled exchange in that direction by 216 (79)~MW and the share of hours in which the schedule reaches at least 95\,\% of offered capacity by 12.1 (2.1) percentage points (Table~S4).
On the same sample, each GW raises the price-based share by 12.0 (2.1) percentage points, so the two measures of congestion respond almost equally (Figure~S5).

\begin{table}[!tbp]
\centering
\small
\caption{Forced SE3 nuclear unavailability and the absolute SE3-SE2 price gap. Linear regression of the hourly absolute gap, in EUR/MWh, on forced unavailability in GW, counted from the first delivery day an outage can affect, with hour and day-of-week fixed effects in all columns and the further controls marked below. Wind and temperature controls are day-ahead wind forecasts and daily mean, minimum and maximum temperature in SE1-SE4. All columns use the same hours, 1 January 2015 to 29 October 2024. Standard errors clustered by month of the sample in parentheses, Newey-West (bandwidth $1.3\sqrt{T}$) in brackets. Data from ENTSO-E prices and unavailability reports and Open-Meteo.}
\label{tab:reggap}
\begin{adjustbox}{max width=\textwidth}
\begin{tabular}{lrrrr}
\toprule
 & (1) & (2) & (3) & (4) \\
\midrule
Forced unavailability (GW) & 1.61 & 6.67 & 5.91 & 6.43 \\
\quad cluster s.e. & (3.36) & (2.13) & (1.78) & (1.80) \\
\quad Newey-West s.e. & [2.87] & [1.76] & [1.49] & [1.50] \\
Planned unavailability (GW) &  &  &  & 2.74 \\
\quad cluster s.e. &  &  &  & (1.46) \\
\quad Newey-West s.e. &  &  &  & [1.02] \\
Month-of-sample fixed effects & no & yes & yes & yes \\
Wind and temperature controls & no & no & yes & yes \\
Planned unavailability control & no & no & no & yes \\
N (hours) & 85,918 & 85,918 & 85,918 & 85,918 \\
Clusters (months) & 118 & 118 & 118 & 118 \\
Adjusted R² & 0.03 & 0.38 & 0.41 & 0.41 \\
\bottomrule
\end{tabular}
\end{adjustbox}

\end{table}

The timing of the effects supports the main estimates, since the coefficients of the days before the start are jointly not different from zero, with $p = 0.42$ for the six days from seven to two days before the start (Figure~\ref{fig:outages}d, Table~S5).
When the outage series is shifted seven days earlier or later, the gap coefficient falls to $-0.74$ (1.08) and 1.68 (0.94)~EUR/MWh, and the share coefficient to $-0.10$ (1.25) and 1.12 (1.07) percentage points.

The estimates also pass falsification checks on other borders and checks that drop parts of the sample.
The same outages show no association with the gap between SE1 and SE2, two northern zones that a loss of supply in SE3 should not separate, at $-0.03$ (0.04)~EUR/MWh, nor with the gap between NO3 and NO4, at $-0.21$ (0.82)~EUR/MWh.
Without 2022 the gap coefficient falls to 4.23 (1.23)~EUR/MWh, while the share coefficient stays at 8.0 (1.7) percentage points.
Leaving out one plant at a time gives gap coefficients of 4.79-7.28~EUR/MWh and share coefficients of 7.6-8.9 percentage points.
Further checks of outage size, a solar control and the capacity-based measure are in Figure~S5 and Supplementary Section~S1.4.
A Tobit model of the gap with a scale that varies by year gives smaller effects than the linear models (Figure~S6), and we keep the linear models as the main specification.
The model ties the effect on the mean gap to the effect on the share, and this restriction is not rejected for a log-concave flow in any period, while its normal form is not rejected pooled and is rejected in P1, where the gap effect is too large for the share effect (Supplementary Section~S1.6, Table~S7).
The cost-margin part of the outage effect is positive in P1, at 5.44 (1.22)~EUR/MWh per GW, and not distinguishable from zero pooled or in the other periods.

An event comparison gives weak support for the same conclusion.
Across the 94 events, the hour-weighted change in the gap is 5.19~EUR/MWh, at the 95.0th percentile of placebo windows drawn from the same calendar month and period, so it passes the pre-set criterion by 0.01~EUR/MWh (Supplementary Section~S1.5).
With placebo windows drawn within 90 days of each event, the change lies at the 82.8th percentile, and Figure~S7 shows the event changes by group.
Pooled over all event and baseline hours, the change in the mean gap is 3.13~EUR/MWh, of which 2.13 comes from a higher share, 0.80 from a higher gap in congested hours and the rest from their interaction.

\begin{figure}[!tbp]
\centering
\includegraphics[width=\textwidth,height=0.72\textheight,keepaspectratio]{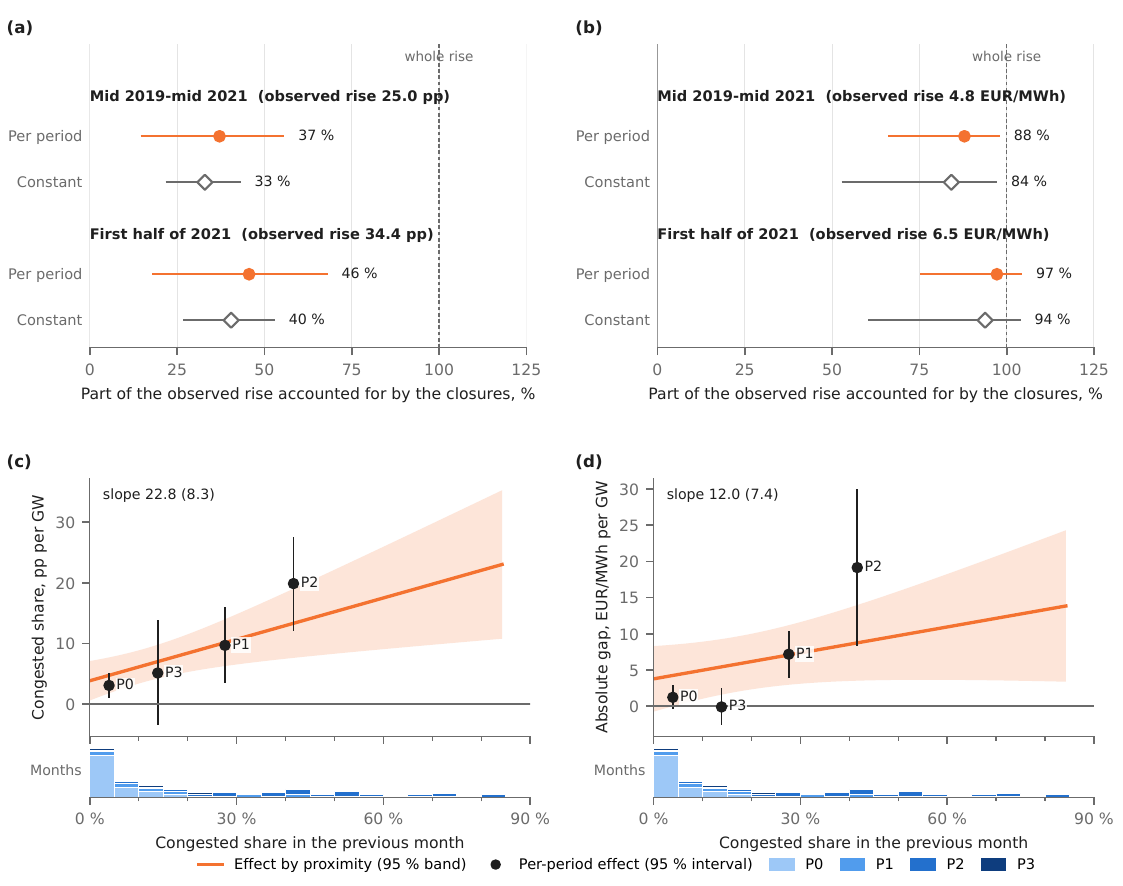}
\caption{The Ringhals closures and the outage effect by the previous month's congested share. (a) Part of the observed rise in the SE3-SE2 congested share that the closures of Ringhals 1 and 2 account for, between P0 and P1 and between P0 and the first half of 2021, when both reactors were closed, with the closed capacity removed along the model curve (Section~\ref{sec:design}). (b) The same for the absolute gap; with the shift of the flow set by the share effect instead, the closures account for 45\,\% and 54\,\% of the rise in the gap (Section~\ref{sec:outages}). In (a) and (b) the per-period rows use the outage effect estimated for P1, and the constant rows use one effect for all years (Table~\ref{tab:reggap}, column 4). The dashed line marks the whole observed rise. (c) Effect per GW on the congested share against the congested share of the previous month, from a regression in which the effect varies linearly with that share, with the per-period effects as dots placed at the mean share of each period. (d) The same for the absolute gap. The bottom strips show the number of months by previous-month share and period. Intervals and bands are 95\,\%, from standard errors clustered by month of the sample. Effects assume that forced-outage timing is as good as random given the controls of Section~\ref{sec:design}. Hourly data, 2015 to 29 October 2024.}
\label{fig:ringhals}
\end{figure}

The outage effect is not constant across periods, as a Wald test rejects equal effects in P0-P3 for both the gap and the share ($p < 0.001$, Figure~S6).
Proposition~\ref{prop:outage} gives a reason to expect this, because the effect of a quantity shock on the share depends on how close the border is to binding.
To test this channel, we let the effect vary with the congested share of the previous month, measured in its outage-free hours.
The effect on the share rises by 22.8 (8.3) percentage points per GW when the previous month's share rises from 0 to 1, that is, by about 2.3 percentage points per GW for each 10 percentage points of previous-month share.
It does not vary with the gas price, at 0.005 (0.056) percentage points per GW for each EUR/MWh of gas when both terms enter (Figure~S6a).
When the effect varies with the density term $\phi(\Phi^{-1}(s))$ that Proposition~\ref{prop:outage} implies for a normal flow (Corollary~\ref{cor:normal}), instead of linearly with the share, its slope is 48.6 (11.8) percentage points per GW per unit of this term.
These results are consistent with Proposition~\ref{prop:outage}, and we read them as heterogeneity of the outage effect rather than as an effect of the share itself.
For the gap the same slope cannot be distinguished from zero, and the data cannot separate proximity from gas (Figure~\ref{fig:ringhals}d, Supplementary Section~S1.6).

Removing the closed capacity along the model curve gives the part of the rise since P0 that the Ringhals closures account for (Figure~\ref{fig:ringhals}).
Between P0 and P1 the congested share rose by 25.0 percentage points, and the closures account for 37\,\% of this rise (95\,\% interval 15-56\,\%), or 33\,\% (22-43\,\%) with a constant effect.
In the first half of 2021, when both reactors were closed, the closures account for 46\,\% (18-68\,\%) of the rise in the share, or 40\,\% with a constant effect.
For the gap, the closures account for 88\,\% (66-98\,\%) of the P0-P1 rise of 4.84~EUR/MWh, or 84\,\% with a constant effect, and for 97\,\% (75-104\,\%) of the rise in the first half of 2021.
Since the gap cannot fall below zero, no attribution can exceed 109\,\% and 107\,\% of these two rises.
The gap numbers rest on the P1 gap effect, which is larger than a normal flow predicts from the P1 share effect (Table~S7).
When the shift of the flow is set by the share effect instead, the closures account for 45\,\% and 54\,\% of the rise in the gap.

\section{Gas moves the gap in congested hours}
\label{sec:gas}

\begin{figure}[!tbp]
\centering
\includegraphics[width=\textwidth,height=0.72\textheight,keepaspectratio]{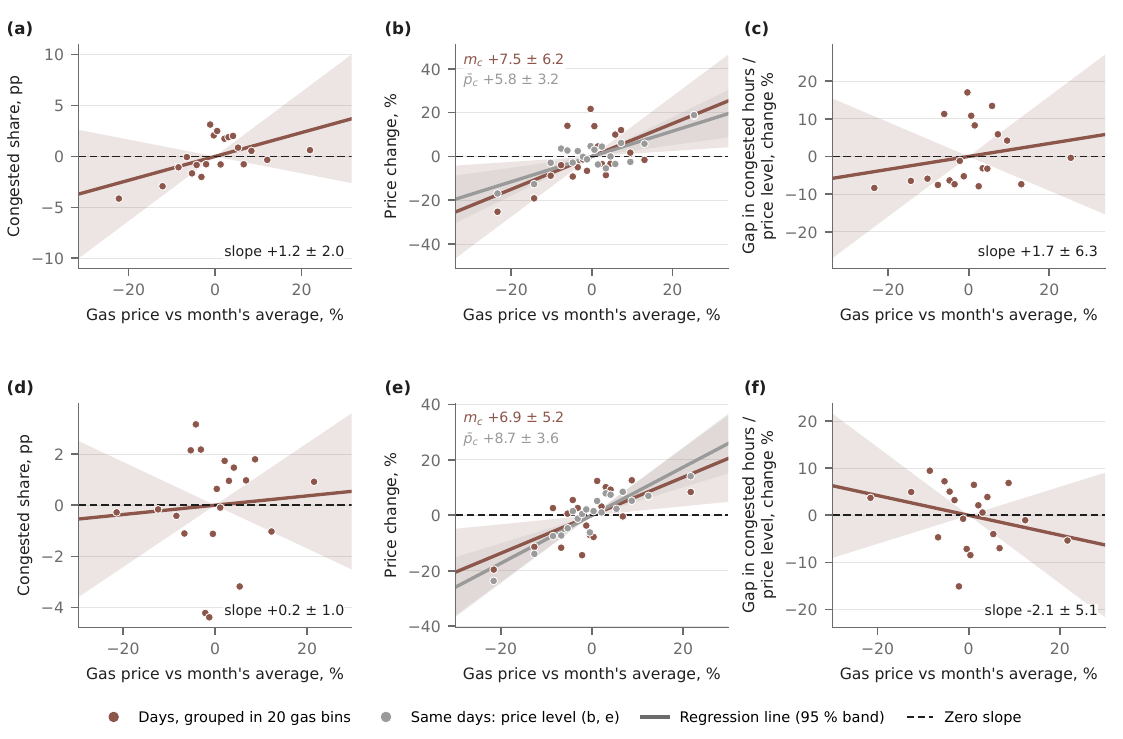}
\caption{Gas within months. (a)-(c) SE3-SE2. (d)-(f) NO2-NO4. (a, d) Congested share, in percentage points. (b, e) Mean gap in congested hours $m_c$ (brown) and mean price of the two zones in those hours $\bar p_c$ (grey), in \%. (c, f) Gap in congested hours relative to the price level, $m_c/\bar p_c$, in \%. Horizontal axes give the daily TTF close against its mean in the same month, in \%. Dots are daily residuals after month-of-sample and day-of-week fixed effects and reservoir and temperature controls, grouped into 20 bins of gas, and lines are the regression fits with 95\,\% bands from standard errors clustered by month of the sample. Slopes are per 0.1 log point of gas, about 10\,\%, and the number after $\pm$ is half the width of the 95\,\% interval. A slope of 1 per 0.1 log point is 10 per log point, the unit of the text. Daily data, December 2017 to October 2024.}
\label{fig:gas}
\end{figure}

The gas test asks whether the congested share responds to gas once season, demand and reservoirs are held fixed.
Within months, the congested share shows no detectable response to gas, at 11.7 (10.2) percentage points per log point of gas for SE3-SE2 and 1.8 (5.2) for NO2-NO4 (Figure~\ref{fig:gas}).
The SE3-SE2 interval is wide, running from about $-8$ to about 32 percentage points per log point.
The gap in congested hours relative to the price level, $\ln(m_c/\bar p_c)$, shows no detectable response to gas either, at 0.17 (0.32) for SE3-SE2 and $-0.21$ (0.26) for NO2-NO4.
Both results are consistent with Assumption~\ref{ass:gas}, under which gas scales the supply curves of both zones and leaves the share and $m_c/\bar p_c$ unchanged.

The gap in congested hours itself moves with gas together with the price level.
In the same daily fits, $\ln m_c$ rises by 0.75 (0.32) per log point of gas for SE3-SE2 and by 0.69 (0.27) for NO2-NO4, while the mean price of the two zones in congested hours rises by 0.58 (0.16) and 0.87 (0.18).
Under Assumption~\ref{ass:gas} these two coefficients are equal and measure the pass-through of gas to prices, which need not be 1, and here they lie between about 0.6 and 0.9.

A comparison across months cannot separate gas from season, demand and reservoirs (Section~\ref{sec:design}).
With this caveat, the SE3-SE2 share rises with gas across months, by 10.1 (3.2) percentage points per log point with year effects (Figure~S8), while the within-month estimate of 11.7 (10.2) cannot be distinguished from zero.
On NO2-NO4, a regression of the hourly congested indicator on the monthly World Bank gas price, with hour, day-of-week, calendar-month and year effects and the reservoir and temperature controls, gives a share that falls with gas, by 1.23 (0.56) percentage points per 10~EUR/MWh, which rejects a common scale or exogenous gas on that pair across months.
With its wide interval, the within-month test cannot rule out a substantial response of the share to gas, and a further test based on Proposition~\ref{prop:threshold} has the predicted sign but is not distinguishable from zero (Supplementary Section~S1.7).

\section{Rent rose first through the share, then the gap}
\label{sec:money}

\begin{figure}[!tbp]
\centering
\includegraphics[width=\textwidth,height=0.6\textheight,keepaspectratio]{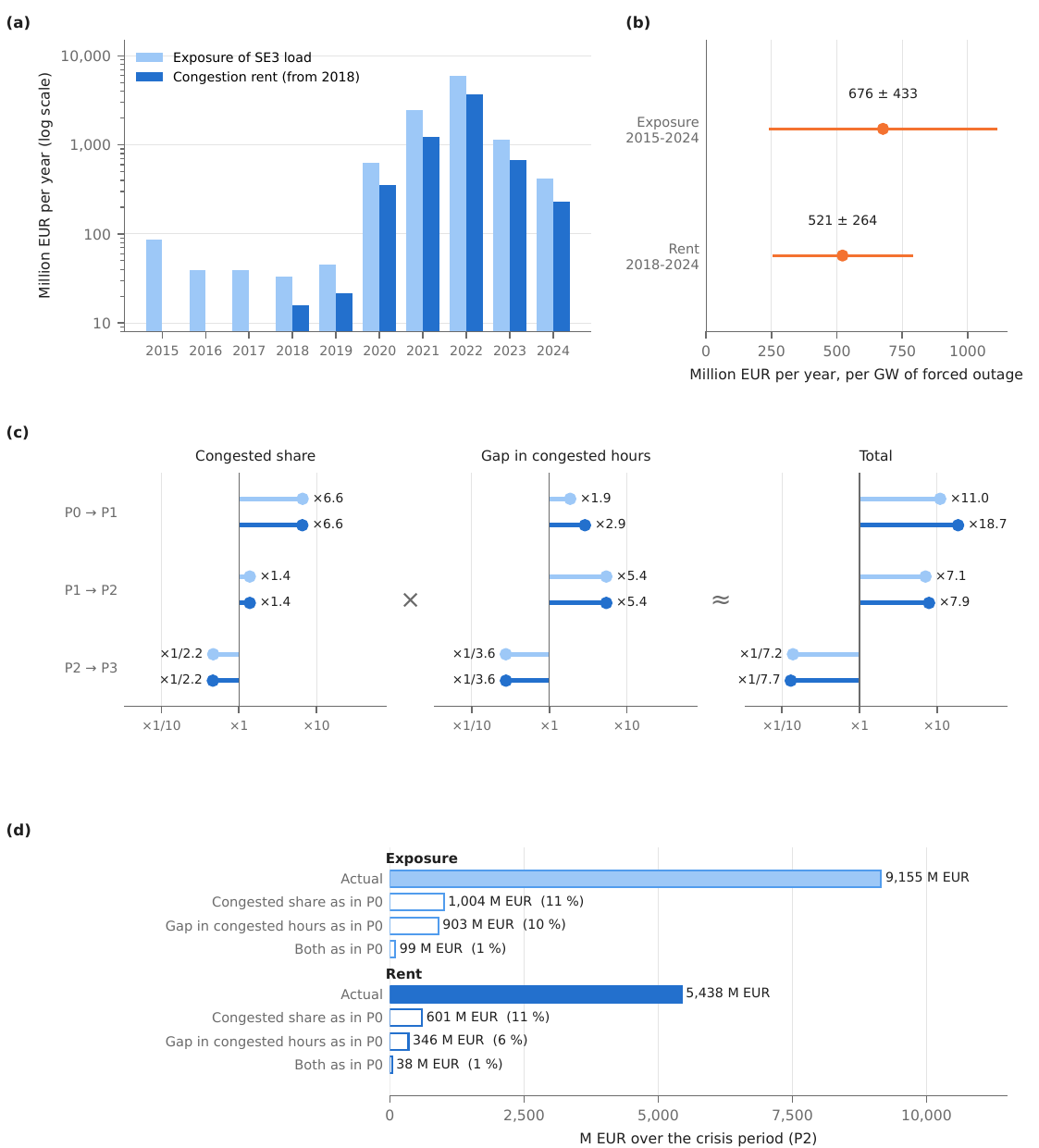}
\caption{The two margins of the SE3-SE2 gap in money. (a) Exposure of SE3 load, the positive part of the SE3-SE2 gap times SE3 load, and the congestion rent on the SE2-SE3 border from 2018, by year, in million EUR (log scale). (b) Effect of one GW of forced SE3 outage on exposure (2015-2024) and rent (2018-2024), in million EUR per GW-year, with 95\,\% intervals from standard errors clustered by month of the sample, where the number after $\pm$ is half the width of the interval. (c) Change between periods of the share, the mean gap in congested hours and their product, as factors, for exposure (light) and rent (dark). (d) Exposure and rent in the crisis period P2, actual and with the share, the gap in congested hours or both held at their P0 levels, as accounting rather than an effect of any shock. Exposure is what southern load pays above the northern price, at realised prices, not a welfare loss, and rent is a transfer to the TSOs. Effects assume that forced-outage timing is as good as random given the controls of Section~\ref{sec:design}. Data from ENTSO-E prices, scheduled exchanges, load and unavailability reports.}
\label{fig:money}
\end{figure}

The congestion rent on a border is the price gap times the scheduled flow towards the dearer zone, summed over hours, and it is a transfer to the TSOs.
On SE2-SE3 it was 22, 552, 5,438 and 232 million EUR in P0 (from 2018, when scheduled exchanges start), P1, P2 and P3 (Figure~\ref{fig:money}, Table~S6).
The rent is exactly the product of hours, the share, the mean gap in congested hours and the flow in congested hours weighted by the gap, so its change splits into the change of each factor in logs.
The rise from P0 to P1 came mostly through the congested share, with $\ln s$ contributing 1.88 of a log change of 2.93 in rent per hour.
The rise from P1 to P2 came mostly through the gap in congested hours, with $\ln m_c$ contributing 1.70 of 2.06.

The exposure of SE3 load is the positive part of the SE3-SE2 gap times SE3 load, summed over hours at realised prices (Supplementary Section~S1.8).
It is what SE3 load pays above the SE2 price, and it is not a welfare loss, a counterfactual bill under a single price or a measure of final incidence.
SE3 exposure was 211, 1,031, 9,155 and 420 million EUR in P0-P3, or 0.54, 6.00, 43.77 and 6.22~EUR per MWh of SE3 load.
In each year from 2018 to 2024 the exposure was 1.6-2.1 times the rent, because exposure applies the gap to all SE3 load while rent applies it only to the flow across the border.
Under the identifying assumption of Section~\ref{sec:design}, forced outages raise the SE2-SE3 rent by 521 (135) million EUR per GW-year over 2018-2024 and the SE3 exposure by 676 (221) million EUR per GW-year over 2015-2024.
The two estimates come from different samples and have wide intervals, so we read them together as about 0.5-0.7 billion EUR per GW-year.

Because the two margins multiply, the money cannot be split between them by addition.
Holding the share at its P0 level, the P2 rent would have been 601 million EUR, or 11\,\% of the actual 5,438 million EUR, and the P2 exposure 1,004 million EUR, or 11\,\% of 9,155 million EUR.
Holding the gap in congested hours at its P0 level instead, the P2 rent would have been 6\,\% and the exposure 10\,\% of the actual amounts.
We measure the rise of the rent against the P2 rent with both margins at their P0 levels, 38 million EUR, so that hours and flow stay at their P2 values.
Of this rise of 5,400 million EUR, 4,529 million EUR (84\,\%) is the joint part, which neither margin would have produced alone.
The same part is 81\,\% of the rise of the exposure (7,347 of 9,056 million EUR).
These counterfactuals are accounting exercises that hold one factor fixed as if the factors were independent, and they do not measure the effect of nuclear closures or of gas.

\section{NO2-NO4: mostly the gap in congested hours}
\label{sec:norway}

Unlike SE3-SE2, the pair NO2-NO4 was already congested in most hours in P0, so it starts from a different point on the frequency margin (Table~\ref{tab:periods}).
Around 28 November 2020 the gap changed sign, and from then on NO2 was the dearer zone in almost every hour.
The gap in congested hours rose while the congested share was already high, and we make no claim about what started this change in late November 2020.
After 2020, NO2 shared a price with NO4 in only 4.8\,\% of hours, and with NO1 in 72.1\,\%, less often than before (Table~\ref{tab:coupling}).

\begin{figure}[!tbp]
\centering
\includegraphics[width=\textwidth,height=0.6\textheight,keepaspectratio]{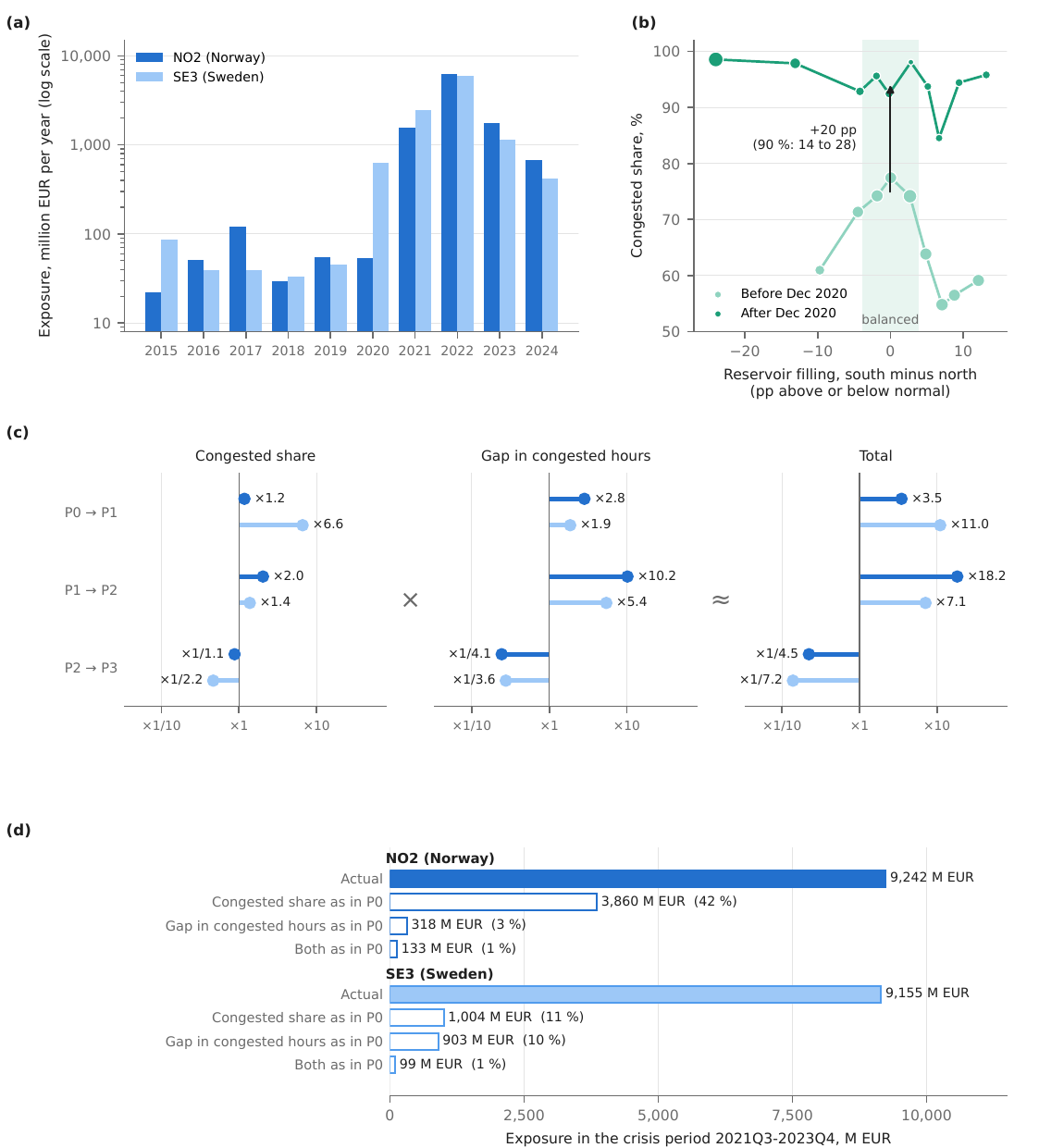}
\caption{NO2-NO4 against SE3-SE2. (a) Exposure of NO2 load (positive part of the NO2-NO4 gap times NO2 load) and of SE3 load, by year, in million EUR (log scale). (b) NO2-NO4 congested share by hydro imbalance, the deviation of reservoir filling from its weekly median in the south (NO1, NO2, NO5) minus that in the north (NO3, NO4), before and after December 2020. The shaded band marks balanced weeks, and the arrow gives the difference in balanced weeks with its 90\,\% block-bootstrap interval. (c) Change between periods of the share, the mean gap in congested hours and exposure, as factors, for NO2 (dark) and SE3 (light). (d) Exposure in P2, actual and with the share, the gap in congested hours or both held at their P0 levels. For NO2 the share counts hours with NO2 dearer than NO4. The rows in (d) are accounting, not causal. Data from ENTSO-E prices and load and NVE reservoir statistics.}
\label{fig:norway}
\end{figure}

Hydrology alone does not account for the rise in the share.
In weeks with balanced reservoirs in the south and the north, the NO2-NO4 share rose from 74.3\,\% before December 2020 to 94.7\,\% after it, by 20.4 percentage points with a 90\,\% interval of 13.7-27.9 (Figure~\ref{fig:norway}b).
The comparisons for NO1-NO3 and NO2-NO5, cable capacity losses and an association with NordLink use are in Figure~S9 and Supplementary Section~S1.9.

The rise of the NO2-NO4 gap is mostly a rise of the gap in congested hours.
With the congested share close to its ceiling in P2 (Table~\ref{tab:periods}), by Corollary~\ref{cor:saturation} a further shock can change the mean gap of the pair mainly through $m_c$.
For the exposure of NO2 load, defined as for SE3 with the positive part of the NO2-NO4 gap, $\ln m_c$ contributes 2.32 of a log change of 2.90 from P1 to P2 (Figure~\ref{fig:norway}c).
NO2 exposure in P2 was 9,242 million EUR, close to the 9,155 million EUR of SE3 with less than half the load (Figure~\ref{fig:norway}a).
Holding the gap in congested hours at its P0 level leaves 3\,\% of the P2 exposure, and holding the share of hours with NO2 dearer at its P0 level leaves 42\,\% (Figure~\ref{fig:norway}d).
This share is one-sided, counting only hours in which NO2 is dearer than NO4, so it is lower in P0 than the two-sided share of Table~\ref{tab:periods}.
On NO2-NO4 most of the P2 exposure therefore rests on the gap in congested hours, in contrast with SE3-SE2 (Section~\ref{sec:money}), again as accounting and not as the effect of a shock.

\begin{table}[!tbp]
\centering
\small
\caption{Price coupling of NO2, as the share of hours, in \%, in which the NO2 day-ahead price is within 0.005~EUR/MWh of the price of the zone in each column. December 2020 is left out of the before and after rows, and P0 covers only 2019Q1-Q2 here. Periods otherwise as in Table~\ref{tab:periods}. DE-LU is the German-Luxembourg zone. Data from ENTSO-E day-ahead prices.}
\label{tab:coupling}
\begin{adjustbox}{max width=\textwidth}
\begin{tabular}{lrrrr}
\toprule
Period & NO1 & NO4 & SE3 & DE-LU \\
\midrule
Before December 2020 (January 2019 to November 2020) & 95.9 & 31.5 & 40.6 & 5.9 \\
After December 2020 (January 2021 to October 2024) & 72.1 & 4.8 & 23.2 & 4.6 \\
P0 (2019Q1-Q2 only) & 96.2 & 44.6 & 53.6 & 10.2 \\
P1 (2019Q3-2021Q2) & 91.5 & 22.1 & 38.4 & 6.5 \\
P2 (2021Q3-2023Q4) & 75.5 & 3.1 & 19.7 & 3.0 \\
P3 (2024Q1-Q3) & 59.1 & 7.2 & 24.5 & 4.1 \\
\bottomrule
\end{tabular}
\end{adjustbox}

\end{table}

\FloatBarrier
\section{Discussion and conclusion}
\label{sec:discussion}

A price gap between zones is the product of how often a border binds and how far prices differ when it binds, and our estimates suggest that different shocks move different factors.
Under the identifying assumption, forced nuclear outages in SE3 raise the SE3-SE2 congested share and the mean gap, and their effect on the share rises with the congested share of the previous month, which is consistent with Proposition~\ref{prop:outage} on a border that binds in less than half of the hours.
They also raised the gap in congested hours in 2019-2021, while over the whole sample this part of the effect is not distinguishable from zero (Supplementary Section~S1.6).
Within months, the gap in congested hours moves with gas and the price level, while the congested share shows no detectable response.
On the Norwegian pair the congested share was close to its ceiling, and most of the crisis-period exposure of NO2 load rests on the gap in congested hours.

These patterns are consistent with the shadow-price reading of the gap.
In the model, a loss of supply in the importing zone pushes the unconstrained flow against the capacity, so that the border binds in more hours and, for a log-concave distribution of the flow, by more in each.
A common scaling of supply curves instead changes the shadow price of each binding hour but not how often the border binds.
The identity in Eq.~\eqref{eq:identity} makes this split measurable from prices alone, and the near-zero threshold $c_0$ keeps a steeper supply curve from raising the measured share.

\citet{Woo2011} find for Texas that higher nuclear output and gas prices raise both the occurrence and the size of positive zonal price differences.
Our contribution is the identification from forced outages and the test of a scaling prediction, not the sign of the gas or nuclear association.
Our estimate for the SE3 price level is close to that of \citet{Lundin2026}, and forced outages also widen the gap to SE2 and raise the congested share over a sample from 2015.
The finding that NO2 rarely shares a price with NO4 after 2020 is consistent with the NordLink results that \citet{Bjorndal2026} report for NO2 against Germany.
Unlike the descriptive statistics of \citet{Marckhoff2009}, our split relates the SE3-SE2 margins to forced outages and to gas.

The causal reading rests on the assumption that forced-outage timing is as good as random given the controls, and it applies to the hourly outage regressions only, while the event comparison passes its placebo criterion narrowly.
The Ringhals shares treat each closure as a forced outage of equal size, leave out slower adjustments of hydro scheduling, trade, demand and investment, and have wide intervals.
The within-month gas test covers only months from December 2017 and leaves a wide interval for the SE3-SE2 share, so it does not settle whether gas scales the two zones alike (Supplementary Section~S1.7).
The Norwegian results are descriptive, because Norway has no quasi-random quantity shock like forced nuclear outages and the NO2-NO4 gap mixes shadow prices on several borders.
The period after flow-based market coupling is only described, because a price gap no longer marks a binding border, and extending the split to the network elements of flow-based coupling is left for future work.
The model is static, with one border and linear supply around the operating point, and it ignores water values, storage and the other borders of SE3.
We therefore use it for the signs of the responses and for the curvature in the Ringhals calculation, not for the size of the slope $b$ or of the share $\theta$ of an outage that reaches the border.
Its log-concave shape is checked only through the sign restriction of Supplementary Section~S1.6.
Finally, exposure is what southern load pays above the northern price at realised prices, and it is not a welfare loss or a measure of final incidence after hedging contracts, retail tariffs and price support.

For policy, the results suggest that a loss of southern supply makes the border bind more often, whereas fuel costs act on the gap in congested hours.
Because the margins multiply, cutting either one by a given fraction cuts the rent, the exposure or the mean gap by the same fraction, and rises on both margins compound, as in the crisis period, when about four fifths of the rise of the SE2-SE3 rent and the SE3 exposure came from the two margins rising together.
In the model, a loss of southern supply acts on the gap like a cut of border capacity, and each unit of capacity lowers the expected gap by the slope times the congested share (Corollary~\ref{cor:capacity}), so the frequency margin also sets how much a change of capacity moves the gap.
Under the identifying assumption, forced outages raise the SE2-SE3 rent and the SE3 exposure by about 0.5-0.7 billion EUR per GW-year in the short run, with wide intervals.
On a pair near saturation, such as NO2-NO4, the congested share has little room to rise further, and most of the money rests on the gap in congested hours.
The identity needs only zonal prices, so the two margins can be measured in any zonal market, provided that congestion is counted from any non-zero gap rather than from a fixed threshold.

\section*{CRediT authorship contribution statement}
\textbf{My Thi Diem Phan}: Conceptualization, Data curation, Formal analysis, Investigation, Methodology, Software, Visualization, Writing - original draft, Writing - review \& editing.
\textbf{Hoai Phuong Ha}: Resources, Validation, Writing - review \& editing.
\textbf{Dat Thanh Nguyen}: Resources, Conceptualization, Methodology, Validation, Writing - review \& editing.

\section*{Declaration of competing interest}
The authors declare that they have no known competing financial interests or personal relationships that could have appeared to influence the work reported in this paper.

\section*{Funding}
This research did not receive any specific grant from funding agencies in the public, commercial, or not-for-profit sectors.

\section*{Data availability}
All data used in the main analysis are publicly available, and most come from the ENTSO-E Transparency Platform \citep{ENTSOE_TP}.
These are day-ahead prices, offered capacity, scheduled exchanges, unavailability reports, wind forecasts, reservoir stored energy and actual total load.
Norwegian reservoir filling comes from the Norwegian Water Resources and Energy Directorate \citep{NVE_magasin}, the gas price from the World Bank \citep{WorldBank_PinkSheet}, exchange rates from the European Central Bank \citep{ECB_fx} and temperatures from the Open-Meteo historical weather service \citep{OpenMeteo}.
The daily TTF close comes from Yahoo Finance \citep{YahooTTF}, and we do not redistribute it.
Table~S1 lists every dataset with its provider, terms, period and resolution.
We used urgent market messages from Nord Pool only to compare our outage series with the outage events of \citet{Lundin2026}.
Nord Pool's terms do not allow us to redistribute them, and they can be obtained from Nord Pool.

\section*{Code availability}
The code that downloads the public data and reproduces every number, table and figure is available from the corresponding author on request.

\section*{Declaration of generative AI and AI-assisted technologies in the manuscript preparation process}
During the preparation of this work the authors used Claude (Anthropic) in order to assist with writing analysis code and drafting and editing text.
After using this tool, the authors reviewed and edited the content as needed and take full responsibility for the content of the published article.

\section*{Acknowledgements}
We thank ENTSO-E, the Norwegian Water Resources and Energy Directorate, the World Bank, the European Central Bank and Open-Meteo for making their data publicly available.

\appendix

\newtheorem{fwlemma}{Lemma}
\newtheorem{fwprop}{Proposition}
\newtheorem{fwcor}{Corollary}
\newtheorem{fwass}{Assumption}
\renewcommand{\thefwass}{A\arabic{fwass}}
\theoremstyle{remark}
\newtheorem*{fwremark}{Remark}
\newcommand{\step}[1]{\par\smallskip\noindent\textit{Step #1.}\ }

\section{The zonal price gap as a shadow price}\label{app:framework}

\ref{app:setup} gives the deterministic model and the shadow-price lemma, and \ref{app:stochastic} adds hour-to-hour variation of the flow and derives the two margins.
\ref{app:outages} and \ref{app:gas} derive the responses to forced outages and to gas, and \ref{app:normal} collects the closed forms of the normal case.
\ref{app:extensions} relaxes the assumptions, and \ref{app:readings} gives two readings of the results.
Each proof is a sequence of numbered steps, and each step names the assumption, fact or result it uses.

\subsection{Setup}\label{app:setup}

Two zones, South $S$ and North $N$, are joined by one link.
Let $F$ be the commercial flow from $N$ to $S$.
The capacity is $K^{+}>0$ from $N$ to $S$ and $K^{-}>0$ from $S$ to $N$.
Residual demand in zone $i$ is
\begin{equation*}
R_i = D_i - G_i ,
\end{equation*}
demand minus must-run generation (nuclear, wind, run-of-river).
Dispatchable hydro is part of the supply curve.

\begin{fwass}[Linear residual supply]\label{ass:linear}
The inverse residual supply is linear around the operating point,
\begin{equation}
p_S = \alpha_S + b_S\,(R_S - F), \qquad p_N = \alpha_N + b_N\,(R_N + F), \qquad b_S, b_N > 0 .
\end{equation}
\end{fwass}

Let $b \equiv b_S + b_N$.
The unconstrained flow is the flow that equalises the two prices.
Setting $p_S = p_N$ and solving for $F$ gives
\begin{equation}
F^{*} = \frac{(\alpha_S-\alpha_N) + b_S R_S - b_N R_N}{b}.
\end{equation}
Market coupling with net transfer capacities (NTC) clears at
\begin{equation*}
F = \min\bigl\{\max\{F^{*}, -K^{-}\},\; K^{+}\bigr\}.
\end{equation*}

\begin{fwlemma}[The gap is a shadow price]\label{lem:shadow}
Under Assumption~\ref{ass:linear},
\begin{equation}\label{eq:shadow}
\Delta p \equiv p_S - p_N = b\,(F^{*} - F) = b\left[(F^{*}-K^{+})^{+} - (-K^{-}-F^{*})^{+}\right].
\end{equation}
\end{fwlemma}

\begin{proof}
\step{1} Subtract the two price equations of Assumption~\ref{ass:linear}:
\begin{equation*}
\Delta p = (\alpha_S - \alpha_N) + b_S R_S - b_N R_N - (b_S + b_N)\,F .
\end{equation*}
\step{2} By the definitions of $F^{*}$ and $b$, the first three terms equal $b\,F^{*}$, so
\begin{equation*}
\Delta p = b\,(F^{*} - F).
\end{equation*}
\step{3} If $-K^{-} \le F^{*} \le K^{+}$, coupling gives $F = F^{*}$, so
\begin{equation*}
F^{*} - F = 0 = (F^{*}-K^{+})^{+} - (-K^{-}-F^{*})^{+}.
\end{equation*}
\step{4} If $F^{*} > K^{+}$, coupling gives $F = K^{+}$, and the second bracket is zero, so
\begin{equation*}
F^{*} - F = (F^{*}-K^{+})^{+}.
\end{equation*}
\step{5} If $F^{*} < -K^{-}$, coupling gives $F = -K^{-}$, and the first bracket is zero, so
\begin{equation*}
F^{*} - F = -(-K^{-}-F^{*})^{+}.
\end{equation*}
\step{6} Steps 3-5 cover all cases, and with Step 2 each gives the right-hand side of \eqref{eq:shadow}.
\end{proof}

\begin{fwcor}
$\Delta p \neq 0$ if and only if $F^{*} \notin [-K^{-}, K^{+}]$.
The link is then at a limit, and the sign of $\Delta p$ gives the binding direction.
A link exactly at its limit can still have $\Delta p = 0$, when $F^{*}$ equals the limit.
\end{fwcor}

\subsection{Stochastic unconstrained flow and the two margins}\label{app:stochastic}

The unconstrained flow varies from hour to hour.
Write it as
\begin{equation*}
F^{*} = \mu + \varepsilon ,
\end{equation*}
where $\mu$ is its mean and $\varepsilon$ has mean zero.

\begin{fwass}[Log-concave variation]\label{ass:dist}
The deviation $\varepsilon$ has a density $f$ that is positive on an interval and log-concave, and $K^{-}$ never binds.
\end{fwass}

Log-concavity holds for the normal, logistic, uniform, Laplace and Gumbel distributions, among others \citep{Bagnoli2005}.
It excludes distributions with tails heavier than exponential, such as the Pareto tail.

Let $t = K^{+} - \mu$ be the distance from the mean flow to the capacity.
Define the survival function, the hazard rate and the mean excess of $\varepsilon$ over $t$,
\begin{equation*}
S(t) = \Pr(\varepsilon > t), \qquad
r(t) = \frac{f(t)}{S(t)}, \qquad
e(t) = E[\varepsilon - t \mid \varepsilon > t],
\end{equation*}
and write $I(t) = \int_t^{\infty} S(v)\,dv$.
By Lemma~\ref{lem:shadow}, with $K^{-}$ never binding and $F^{*} - K^{+} = \varepsilon - t$,
\begin{equation*}
\Delta p = b\,(\varepsilon - t)^{+}.
\end{equation*}
Three facts about $S$, $r$ and $e$ are used throughout.
\begin{enumerate}
\item[(G1)] $E[(\varepsilon - t)^{+}] = I(t) = S(t)\,e(t)$.
\item[(G2)] $e'(t) = r(t)\,e(t) - 1$.
\item[(G3)] Under Assumption~\ref{ass:dist}, $e'(t) \le 0$, so $0 \le r(t)\,e(t) \le 1$.
\end{enumerate}

\begin{proof}[Proof of (G1)]
\step{1} Write the expectation as an integral over the density:
\begin{equation*}
E[(\varepsilon - t)^{+}] = \int_t^{\infty} (v - t)\, f(v)\,dv .
\end{equation*}
\step{2} Integrate by parts with $-S' = f$:
\begin{equation*}
\int_t^{\infty} (v - t)\, f(v)\,dv = \Bigl[-(v-t)\,S(v)\Bigr]_t^{\infty} + \int_t^{\infty} S(v)\,dv .
\end{equation*}
\step{3} The boundary term vanishes because $\varepsilon$ has a finite mean, which leaves
\begin{equation*}
E[(\varepsilon - t)^{+}] = I(t).
\end{equation*}
\step{4} By the definition of $e$ as a conditional mean, $E[(\varepsilon - t)^{+}] = \Pr(\varepsilon > t)\,E[\varepsilon - t \mid \varepsilon > t]$, so
\begin{equation*}
I(t) = S(t)\,e(t). \qedhere
\end{equation*}
\end{proof}

\begin{proof}[Proof of (G2)]
\step{1} By (G1), $e = I/S$, with $I' = -S$ and $S' = -f$.
\step{2} The quotient rule gives
\begin{equation*}
e'(t) = \frac{I'(t)\,S(t) - I(t)\,S'(t)}{S(t)^{2}} = \frac{-S(t)^{2} + I(t)\,f(t)}{S(t)^{2}} .
\end{equation*}
\step{3} Split the fraction and use $f/S = r$ and $I/S = e$:
\begin{equation*}
e'(t) = -1 + \frac{f(t)}{S(t)}\cdot\frac{I(t)}{S(t)} = r(t)\,e(t) - 1 . \qedhere
\end{equation*}
\end{proof}

\begin{proof}[Proof of (G3)]
\step{1} By Assumption~\ref{ass:dist}, $f$ is log-concave, so $S$ is log-concave, and so is its integral $I$ over $[t,\infty)$ \citep{Bagnoli2005}.
\step{2} Log-concavity of $I$ means that its log-derivative is non-increasing; by $I' = -S$ and (G1),
\begin{equation*}
\frac{d}{dt}\ln I(t) = \frac{-S(t)}{I(t)} = -\frac{1}{e(t)} \quad\text{is non-increasing in } t.
\end{equation*}
\step{3} Hence $1/e$ is non-decreasing, and $e$ is non-increasing:
\begin{equation*}
e'(t) \le 0 .
\end{equation*}
\step{4} By (G2), $r\,e = 1 + e' \le 1$, and $r\,e \ge 0$ because both factors are non-negative:
\begin{equation*}
0 \le r(t)\,e(t) \le 1 . \qedhere
\end{equation*}
\end{proof}

\begin{fwprop}[The two margins]\label{prop:tobit}
Under Assumptions~\ref{ass:linear} and~\ref{ass:dist},
\begin{gather}
s \equiv \Pr(\Delta p>0) = S(t), \qquad
m_c \equiv E[\Delta p \mid \Delta p>0] = b\,e(t),\\[4pt]
E[\Delta p] = s\, m_c = b\int_t^{\infty} S(v)\,dv .
\end{gather}
\end{fwprop}

\begin{proof}
\step{1} By Lemma~\ref{lem:shadow}, $\Delta p = b(\varepsilon - t)^{+}$ is positive exactly when $\varepsilon > t$, so
\begin{equation*}
s = \Pr(\varepsilon > t) = S(t).
\end{equation*}
\step{2} In congested hours the gap is $b(\varepsilon - t)$, so by the definition of $e$
\begin{equation*}
m_c = b\,E[\varepsilon - t \mid \varepsilon > t] = b\,e(t).
\end{equation*}
\step{3} Since $\Delta p = 0$ outside congestion, the law of total expectation gives
\begin{equation*}
E[\Delta p] = s\,m_c .
\end{equation*}
\step{4} By Steps 1-2 and (G1), $s\,m_c = b\,S(t)\,e(t) = b\,I(t)$, which is the integral in the statement.
\end{proof}

\subsection{Forced outages}\label{app:outages}

\begin{fwass}[Outage]\label{ass:outage}
A forced outage of size $x$ in $S$ raises $R_S$ by $x$, so
\begin{equation*}
\mu(x) = \mu_0 + \theta x, \qquad \theta = \frac{b_S}{b} \in (0,1).
\end{equation*}
The outage does not change $b$ or the distribution of $\varepsilon$.
\end{fwass}

The value of $\theta$ follows from the formula for $F^{*}$, since $\partial F^{*}/\partial R_S = b_S/b$.
Throughout this section,
\begin{equation*}
t = K^{+} - \mu_0 - \theta x, \qquad \frac{\partial t}{\partial x} = -\theta .
\end{equation*}

\begin{fwprop}[Outages raise the share and do not lower the gap in congested hours]\label{prop:outage}
Under Assumptions~\ref{ass:linear}-\ref{ass:outage},
\begin{equation}
\frac{\partial s}{\partial x} = \theta\, f(t) > 0, \qquad
\frac{\partial m_c}{\partial x} = b\theta\,\bigl(1 - r(t)\,e(t)\bigr) \in [0, b\theta], \qquad
\frac{\partial b}{\partial x} = 0 .
\end{equation}
\end{fwprop}

\begin{proof}
\step{1} By Proposition~\ref{prop:tobit}, $s = S(t)$; with $S' = -f$ and $\partial t/\partial x = -\theta$,
\begin{equation*}
\frac{\partial s}{\partial x} = -f(t)\,(-\theta) = \theta\, f(t).
\end{equation*}
\step{2} This is positive because $f>0$ on the support (Assumption~\ref{ass:dist}) and $\theta > 0$ (Assumption~\ref{ass:outage}).
\step{3} By Proposition~\ref{prop:tobit}, $m_c = b\,e(t)$, with $b$ fixed by Assumption~\ref{ass:outage}; by (G2),
\begin{equation*}
\frac{\partial m_c}{\partial x} = b\,e'(t)\,(-\theta) = b\theta\,\bigl(1 - r(t)\,e(t)\bigr).
\end{equation*}
\step{4} By (G3), $0 \le r\,e \le 1$, so
\begin{equation*}
b\theta\,\bigl(1 - r(t)\,e(t)\bigr) \in [0, b\theta].
\end{equation*}
\step{5} $\partial b/\partial x = 0$ is part of Assumption~\ref{ass:outage}.
\end{proof}

The effect on the share, $\theta f(t)$, is largest when the capacity lies at the mode of $F^{*}$.
For a symmetric unimodal density, such as the normal, it therefore rises with $s$ as long as $s < 1/2$.

\begin{fwprop}[Extensive and intensive margins]\label{prop:mm}
Under Assumptions~\ref{ass:linear}-\ref{ass:outage},
\begin{equation}
\frac{\partial E[\Delta p]}{\partial x} = m_c\frac{\partial s}{\partial x} + s\frac{\partial m_c}{\partial x} = b\theta\,s .
\end{equation}
\end{fwprop}

\begin{proof}
\step{1} By Proposition~\ref{prop:tobit}, $E[\Delta p] = b\,I(t)$, with $I'(t) = -S(t)$.
\step{2} With $\partial t/\partial x = -\theta$ and $b$ fixed (Assumption~\ref{ass:outage}),
\begin{equation*}
\frac{\partial E[\Delta p]}{\partial x} = b\,\bigl(-S(t)\bigr)\,(-\theta) = b\theta\,S(t) = b\theta\,s .
\end{equation*}
\step{3} The split into the two terms is the product rule applied to $E[\Delta p] = s\,m_c$ (Proposition~\ref{prop:tobit}).
\step{4} As a check, insert Proposition~\ref{prop:outage} with $f = r\,S = r\,s$ and $m_c = b\,e$:
\begin{equation*}
m_c\,\frac{\partial s}{\partial x} + s\,\frac{\partial m_c}{\partial x}
  = b\,e\,\theta\,r\,s + s\,b\theta\,(1 - r\,e)
  = b\theta\,s . \qedhere
\end{equation*}
\end{proof}

This is the split of \citet{McDonald1980}, which holds here for every log-concave distribution and not only for the normal.
The extensive margin is the frequency margin $s$, and the intensive margin is the cost margin $m_c$.
The effect of the outage on $b(F^{*}-K^{+})$, the gap before the floor at zero, is $b\theta$.
The slope of the conditional mean in congested hours is $b\theta\,(1 - r\,e)$.
A regression on congested hours only approximates this slope, since $m_c$ is non-linear in $x$.

\begin{fwcor}[Saturation]\label{cor:saturation}
Suppose that the support of $\varepsilon$ is unbounded below, as for the normal.
As $s \to 1$ ($t \to -\infty$),
\begin{equation*}
\frac{\partial s}{\partial x} \to 0, \qquad \frac{\partial m_c}{\partial x} \to b\theta .
\end{equation*}
When a link is almost always full, outages, cables and capacity move the gap, in the limit, only through $m_c$, the intensive margin.
\end{fwcor}

\begin{proof}
\step{1} A log-concave density (Assumption~\ref{ass:dist}) with support unbounded below has a lower tail that decays at least exponentially, so
\begin{equation*}
f(t) \to 0, \qquad |t|\,f(t) \to 0 \qquad (t \to -\infty).
\end{equation*}
\step{2} By Proposition~\ref{prop:outage} and Step 1,
\begin{equation*}
\frac{\partial s}{\partial x} = \theta f(t) \to 0 .
\end{equation*}
\step{3} By (G1) and $E[\varepsilon] = 0$,
\begin{equation*}
S(t)\,e(t) = E[(\varepsilon - t)^{+}] \le E|\varepsilon| + |t| .
\end{equation*}
\step{4} By the definition of $r$, Step 3, Step 1 and $S(t) \to 1$,
\begin{equation*}
r(t)\,e(t) = \frac{f(t)\,S(t)\,e(t)}{S(t)^{2}} \le \frac{f(t)\,\bigl(E|\varepsilon| + |t|\bigr)}{S(t)^{2}} \to 0 .
\end{equation*}
\step{5} By Proposition~\ref{prop:outage} and Step 4,
\begin{equation*}
\frac{\partial m_c}{\partial x} = b\theta\,(1 - r\,e) \to b\theta . \qedhere
\end{equation*}
\end{proof}

\begin{fwcor}[Supply and capacity act through one distance]\label{cor:capacity}
Under Assumptions~\ref{ass:linear}-\ref{ass:outage}, the mean flow $\mu$ and the capacity $K^{+}$ enter $s$, $m_c$ and $E[\Delta p]$ only through $t = K^{+} - \mu$.
So an outage of $x$ acts on the gap like a cut of $\theta x$ in capacity, a rise of capacity by $k$ acts like a fall of $\mu$ by $k$, and
\begin{equation*}
\frac{\partial E[\Delta p]}{\partial K^{+}} = -\,b\,s .
\end{equation*}
The frequency margin therefore sets how much a change of capacity moves the gap.
On a saturated border, $s \approx 1$ and each unit of capacity lowers the expected gap by about $b$.
\end{fwcor}

\begin{proof}
\step{1} By Proposition~\ref{prop:tobit}, $s = S(t)$, $m_c = b\,e(t)$ and $E[\Delta p] = b\,I(t)$, in which $\mu$ and $K^{+}$ appear only through $t = K^{+} - \mu$.
\step{2} By Assumption~\ref{ass:outage}, an outage of $x$ changes $t$ by $-\theta x$, which is the change in $t$ from a cut of $\theta x$ in $K^{+}$:
\begin{equation*}
t = (K^{+} - \theta x) - \mu_0 .
\end{equation*}
\step{3} By Step 1 with $I' = -S$ and $\partial t/\partial K^{+} = 1$,
\begin{equation*}
\frac{\partial E[\Delta p]}{\partial K^{+}} = b\,I'(t) = -\,b\,S(t) = -\,b\,s . \qedhere
\end{equation*}
\end{proof}

This is a statement about the gap, not about welfare or congestion rent.
The expected rent $K^{+}E[\Delta p]$ has derivative $E[\Delta p] - K^{+}b\,s$ with respect to $K^{+}$, which can take either sign.
Section~\ref{sec:outages} finds that offered capacity did not change with forced outages, so the measured outage effect runs through $\mu$ and not through $K^{+}$.

\subsection{Gas}\label{app:gas}

\begin{fwass}[Gas scales both supply curves]\label{ass:gas}
For $i \in \{S,N\}$,
\begin{equation*}
\alpha_i = \kappa(g)\,a_i, \qquad b_i = \kappa(g)\,\beta_i,
\end{equation*}
with $\kappa'>0$ and the same $\kappa$ in both zones.
\end{fwass}

Let $\beta = \beta_S+\beta_N$, so that $b = \kappa(g)\,\beta$.

\begin{fwprop}[Gas moves only the slope]\label{prop:gas}
Under Assumptions~\ref{ass:linear}, \ref{ass:dist} and~\ref{ass:gas},
\begin{equation*}
\frac{\partial s}{\partial g} = 0, \qquad
\frac{\partial \ln m_c}{\partial \ln \kappa} = 1,
\end{equation*}
the expected excess flow $E[F^{*}-K^{+} \mid F^{*}>K^{+}] = e(t)$ does not depend on $g$, and neither does the ratio $m_c/\bar p_c$, where $\bar p_c$ is the mean price of the two zones in congested hours.
Equivalently, $\ln m_c$ and $\ln \bar p_c$ move with gas by the same amount, the pass-through of gas to $\kappa$.
\end{fwprop}

\begin{proof}
\step{1} Substitute Assumption~\ref{ass:gas} into the formula for $F^{*}$; $\kappa$ cancels:
\begin{equation*}
F^{*} = \frac{\kappa\bigl[(a_S - a_N) + \beta_S R_S - \beta_N R_N\bigr]}{\kappa\,\beta}
      = \frac{(a_S - a_N) + \beta_S R_S - \beta_N R_N}{\beta}.
\end{equation*}
\step{2} By Step 1, neither $\mu$ nor the distribution of $\varepsilon$ depends on $g$, and hence neither does $t$; by Proposition~\ref{prop:tobit},
\begin{equation*}
\frac{\partial s}{\partial g} = S'(t)\,\frac{\partial t}{\partial g} = 0 .
\end{equation*}
\step{3} By Proposition~\ref{prop:tobit} and $b = \kappa\beta$,
\begin{equation*}
m_c = \kappa\,\beta\,e(t),
\end{equation*}
which is proportional to $\kappa$ because $t$ does not depend on $g$ (Step 2), so $\partial \ln m_c/\partial \ln \kappa = 1$.
\step{4} By Step 3, the expected excess flow is
\begin{equation*}
\frac{m_c}{b} = e(t),
\end{equation*}
which contains no $\kappa$.
\step{5} At a given flow, both zone prices of Assumption~\ref{ass:linear} are proportional to $\kappa$ under Assumption~\ref{ass:gas}, and by Step 1 the flows do not depend on $g$, so
\begin{equation*}
\bar p_c \propto \kappa .
\end{equation*}
\step{6} By Steps 3 and 5, $m_c/\bar p_c$ does not depend on $g$, and $\ln m_c$ and $\ln \bar p_c$ both move by $d\ln\kappa$.
\end{proof}

\begin{fwprop}[A positive threshold mixes frequency and cost]\label{prop:threshold}
Under Assumptions~\ref{ass:linear} and~\ref{ass:dist}, for a threshold $c \ge 0$,
\begin{equation}
s_c \equiv \Pr(\Delta p > c) = S\!\left(t + \frac{c}{b}\right), \qquad
\frac{\partial s_c}{\partial b} = f\!\left(t + \frac{c}{b}\right)\frac{c}{b^{2}} \ge 0,
\end{equation}
which is zero at $c = 0$ and positive for $c > 0$ when $t + c/b$ lies inside the support.
\end{fwprop}

\begin{proof}
\step{1} By Lemma~\ref{lem:shadow}, $\Delta p = b(\varepsilon - t)^{+}$, so
\begin{equation*}
\Delta p > c
\iff b\,(\varepsilon - t) > c
\iff \varepsilon > t + \frac{c}{b} .
\end{equation*}
\step{2} By the definition of $S$ and Step 1,
\begin{equation*}
s_c = S(t + c/b).
\end{equation*}
\step{3} Differentiate with $t$ held fixed and use $S' = -f$:
\begin{equation*}
\frac{\partial s_c}{\partial b} = -f\!\left(t + \frac{c}{b}\right)\cdot\left(-\frac{c}{b^{2}}\right) = f\!\left(t + \frac{c}{b}\right)\frac{c}{b^{2}} .
\end{equation*}
\step{4} The factor $c$ makes this zero at $c=0$, and $f>0$ on the support (Assumption~\ref{ass:dist}) makes it positive for $c>0$ there.
\end{proof}

Under Assumption~\ref{ass:gas}, $b = \kappa(g)\,\beta$ with $t$ fixed.
So a fixed $c > 0$ makes the measured congested share rise with gas, although $s = s_c$ at $c = 0$ does not.
For a relative threshold $c = r_c\bar p$ with $\bar p = \kappa(g)\,\pi$, where $\pi$ is the mean price at $\kappa = 1$,
\begin{equation*}
\frac{c}{b} = \frac{r_c\,\kappa\,\pi}{\kappa\,\beta} = \frac{r_c\pi}{\beta},
\end{equation*}
and $\partial s_c/\partial g = 0$.

For every $c$, the law of total expectation gives
\begin{equation*}
E[\Delta p] = s_c\, m_c(c) + (1-s_c)\, m_n(c), \qquad m_n(c) = E[\Delta p \mid \Delta p \le c].
\end{equation*}
The remainder $(1-s_c)\,m_n(c)$ lies in $[0, c]$ and is zero only at $c = 0$.
Section~\ref{sec:identity} sets $c = c_0$, which on the 0.01\,EUR/MWh price grid is the case $c = 0$ of Propositions~\ref{prop:tobit} to~\ref{prop:threshold}.

\begin{fwremark}[Testable implication]
If gas scales the two zones differently ($\kappa_S \neq \kappa_N$), then $F^{*}$ depends on $\kappa_S/\kappa_N$, and $s$ moves with gas.
A non-zero response of $s$ to gas is therefore evidence against the common scale in Assumption~\ref{ass:gas} or against exogenous gas, not against Lemma~\ref{lem:shadow}.
\end{fwremark}

\subsection{The normal case}\label{app:normal}

Let $\varepsilon \sim N(0,\sigma^{2})$ and define
\begin{equation*}
z = \frac{\mu - K^{+}}{\sigma} = -\frac{t}{\sigma}, \qquad
\lambda(z) = \frac{\phi(z)}{\Phi(z)}, \qquad
V(z) = 1 - \lambda(z)\bigl(z+\lambda(z)\bigr).
\end{equation*}
Two facts about the standard normal give closed forms.
\begin{enumerate}
\item[(F1)] $E[\eta \mid \eta > -z] = \lambda(z)$ for $\eta \sim N(0,1)$.
\item[(F2)] $\lambda'(z) = -\lambda(z)\bigl(z+\lambda(z)\bigr)$, because $\phi'(z) = -z\,\phi(z)$.
Moreover $V(z) = \operatorname{Var}(\eta \mid \eta > -z)$, which lies in $(0,1)$ for every finite $z$.
\end{enumerate}

\begin{fwcor}[Normal case]\label{cor:normal}
Under Assumptions~\ref{ass:linear} and~\ref{ass:dist} with $\varepsilon \sim N(0,\sigma^{2})$,
\begin{gather*}
S(t) = \Phi(z), \qquad
r(t) = \frac{\lambda(z)}{\sigma}, \qquad
e(t) = \sigma\bigl(z + \lambda(z)\bigr), \qquad
r(t)\,e(t) = \lambda(z)\bigl(z+\lambda(z)\bigr) = 1 - V(z),\\[4pt]
s = \Phi(z), \qquad
m_c = b\,\sigma\,\bigl(z+\lambda(z)\bigr), \qquad
E[\Delta p] = b\bigl[(\mu-K^{+})\,\Phi(z) + \sigma\,\phi(z)\bigr],\\[4pt]
\frac{\partial E[\Delta p]}{\partial \sigma} = b\,\phi(z) > 0, \qquad
s_c = \Phi\bigl(z - c/(b\sigma)\bigr).
\end{gather*}
Under Assumption~\ref{ass:outage} in addition,
\begin{equation*}
\frac{\partial s}{\partial x} = \frac{\theta}{\sigma}\,\phi(z), \qquad
\frac{\partial m_c}{\partial x} = b\theta\, V(z) \in (0, b\theta), \qquad
\frac{\partial E[\Delta p]}{\partial x} = b\theta\,\Phi(z),
\end{equation*}
and the slope of the conditional mean in congested hours is $b\theta\,V(z)$.
\end{fwcor}

\begin{proof}
\step{1} Write $\varepsilon = \sigma\eta$ with $\eta \sim N(0,1)$; then $\varepsilon > t \iff \eta > -z$, and by symmetry of $\phi$
\begin{equation*}
S(t) = \Pr(\eta > -z) = \Phi(z), \qquad f(t) = \frac{\phi(z)}{\sigma}, \qquad r(t) = \frac{\phi(z)}{\sigma\,\Phi(z)} = \frac{\lambda(z)}{\sigma}.
\end{equation*}
\step{2} By (F1) and $t = -\sigma z$,
\begin{equation*}
e(t) = E[\sigma\eta + \sigma z \mid \eta > -z] = \sigma\bigl(z + \lambda(z)\bigr).
\end{equation*}
\step{3} By Steps 1-2 and the definition of $V$,
\begin{equation*}
r(t)\,e(t) = \lambda(z)\bigl(z+\lambda(z)\bigr) = 1 - V(z).
\end{equation*}
\step{4} By Proposition~\ref{prop:tobit} and Steps 1-2, $s = \Phi(z)$ and $m_c = b\sigma(z + \lambda(z))$, and with $\sigma z = \mu - K^{+}$,
\begin{equation*}
E[\Delta p] = s\,m_c = b\sigma\,\bigl(z\,\Phi(z) + \phi(z)\bigr) = b\bigl[(\mu-K^{+})\,\Phi(z) + \sigma\,\phi(z)\bigr].
\end{equation*}
\step{5} By Step 4, $E[\Delta p] = b\sigma\,h(z)$ with $h(z) = z\,\Phi(z) + \phi(z)$; with $h'(z) = \Phi(z)$ and $\partial z/\partial\sigma = -z/\sigma$ at a fixed $\mu$,
\begin{equation*}
\frac{\partial E[\Delta p]}{\partial \sigma} = b\,h(z) + b\sigma\,\Phi(z)\Bigl(-\frac{z}{\sigma}\Bigr) = b\,\phi(z).
\end{equation*}
\step{6} By Proposition~\ref{prop:threshold} and Step 1 with $t + c/b$ in place of $t$,
\begin{equation*}
s_c = \Phi\bigl(-(t + c/b)/\sigma\bigr) = \Phi\bigl(z - c/(b\sigma)\bigr).
\end{equation*}
\step{7} By Proposition~\ref{prop:outage}, Step 1 and Step 3,
\begin{equation*}
\frac{\partial s}{\partial x} = \theta f(t) = \frac{\theta}{\sigma}\,\phi(z), \qquad
\frac{\partial m_c}{\partial x} = b\theta\,(1 - r\,e) = b\theta\,V(z),
\end{equation*}
which lies in $(0, b\theta)$ by (F2); this is also the slope of the conditional mean in congested hours.
\step{8} By Proposition~\ref{prop:mm} and Step 1,
\begin{equation*}
\frac{\partial E[\Delta p]}{\partial x} = b\theta\,s = b\theta\,\Phi(z). \qedhere
\end{equation*}
\end{proof}

With both directions and a normal $\varepsilon$, let
\begin{equation*}
z^{+} = \frac{\mu-K^{+}}{\sigma}, \qquad z^{-} = \frac{-K^{-}-\mu}{\sigma}.
\end{equation*}
The same argument with $-\varepsilon$ in place of $\varepsilon$ gives $\Pr(\Delta p<0) = \Phi(z^{-})$ and
\begin{equation*}
E[\Delta p] = b\bigl[(\mu-K^{+})\,\Phi(z^{+}) + \sigma\,\phi(z^{+})\bigr] - b\bigl[(-K^{-}-\mu)\,\Phi(z^{-}) + \sigma\,\phi(z^{-})\bigr].
\end{equation*}

\subsection{Extensions}\label{app:extensions}

\begin{fwremark}[Non-linear supply]
Assumption~\ref{ass:linear} is needed for the closed forms of $m_c$, not for the statements about the share or about gas.
Let $p_S = \kappa(g)\,P_S(R_S - F)$ and $p_N = \kappa(g)\,P_N(R_N + F)$ with $P_S$ and $P_N$ increasing.
The unconstrained flow solves
\begin{equation*}
P_S(R_S - F^{*}) = P_N(R_N + F^{*}),
\end{equation*}
in which $\kappa$ does not appear, so the share $s = \Pr(F^{*} > K^{+})$ does not depend on gas.
In congested hours $F = K^{+}$ and
\begin{equation*}
\Delta p = \kappa(g)\,\bigl[P_S(R_S - K^{+}) - P_N(R_N + K^{+})\bigr],
\end{equation*}
so $m_c$ and $\bar p_c$ are proportional to $\kappa$, as in Proposition~\ref{prop:gas}.
A loss of southern supply raises $R_S$, and by the implicit function theorem
\begin{equation*}
\frac{\partial F^{*}}{\partial R_S} = \frac{P_S'}{P_S' + P_N'} \in (0,1),
\end{equation*}
so $F^{*}$ rises in every hour and the share rises.
It also raises the gap in every hour that was already congested, while the hours that become congested enter with small gaps, so the sign of the response of $m_c$ depends on the distribution, as in the two cases below.

\emph{Convex supply.}
If the merit order is convex, a loss of southern supply makes it steeper, $b = b(x)$ with $b'(x) \ge 0$.
Holding $\theta$ fixed to first order, the share $s = S(t)$ and its response $\partial s/\partial x = \theta f(t)$ do not depend on $b$ and are unchanged, and
\begin{equation*}
\frac{\partial m_c}{\partial x} = b'(x)\,e(t) + b\theta\,\bigl(1 - r(t)\,e(t)\bigr) \;\ge\; b\theta\,\bigl(1 - r(t)\,e(t)\bigr).
\end{equation*}
So the linear model understates the response of the cost margin to outages, and the signs of Proposition~\ref{prop:outage} are unchanged.

\emph{Heavy tails.}
Log-concavity matters for the cost margin only.
If the mean excess rises with $t$, as for a Pareto tail, then $1 - r\,e = -e'(t) < 0$, and an outage lowers $m_c$ while it still raises $s$.
The hours that become congested are then mildly congested and pull the mean gap in congested hours down.
The sign of the response of $m_c$ to outages is therefore a test of the shape of the distribution near the capacity.
\end{fwremark}

\begin{fwremark}[Trade with a third market]
Suppose that $S$ also trades with an outside market $C$, such as the continent, at a price $p_C$ that does not depend on this trade.
$S$ exports $X$ to $C$, with $-K_M \le X \le K_X$, so that $p_S = \alpha_S + b_S\,(R_S + X - F)$.
Coupling sets $X = K_X$ when $S$ is cheaper than $C$ at full export, $X = -K_M$ when $S$ is dearer than $C$ at full import, and $p_S = p_C$ in between.
For a northern flow $F$ the southern price is therefore a median,
\begin{gather*}
p_S(F) = \operatorname{med}\bigl\{p_M(F),\; p_C,\; p_X(F)\bigr\}, \\
p_M(F) = \alpha_S + b_S\,(R_S - K_M - F), \qquad
p_X(F) = \alpha_S + b_S\,(R_S + K_X - F).
\end{gather*}
The price $p_S(F)$ does not rise with $F$ and $p_N(F)$ rises with $F$, so the clearing flow is unique, and the gap is $\Delta p = \bigl[p_S(K^{+}) - p_N(K^{+})\bigr]^{+}$.
With $K_X = K_M = 0$ the three prices coincide, and the model is the two-zone model above.
The state of an hour can be read from prices.
$S$ is below $C$ when the export link is full, equal to $C$ when the two are coupled and $C$ sets the southern price, and above $C$ when the import link is full.
Three implications follow.
\begin{enumerate}
\item An outage of $x$ in $S$ raises $p_M$ and $p_X$ by $b_S x$ and leaves $p_C$ unchanged.
As long as $p_C$ stays the median, $C$ absorbs the outage, and the outage cannot turn the hour into a congested hour.
It can do so once $p_M$ or $p_X$ is the median, which is the case when $S$ is below or above $C$, and also when the outage is large enough to lift $p_M$ above $p_C$.
An outage also moves the state of the hour itself, because once the northern link is full the next source is lower exports at the outside price.
\item Let gas scale the supply curves of $S$ and $N$ by $\kappa(g)$ and the outside price by $\kappa_C(g)$.
After division by $\kappa$ only the ratio $\kappa_C/\kappa$ is left, and it enters only through the middle term of the median.
Proposition~\ref{prop:gas} therefore holds when the scale is common to all three markets, and in every hour whose median is $p_M$ or $p_X$.
The share can move with gas only through hours in which $C$ sets the southern price, and only if $\kappa_C/\kappa$ moves with gas.
\item Export capacity $K_X$ enters $p_X$ like an outage of the same size, so more cable capacity towards a dearer market acts as a quantity shock in hours with full export.
\end{enumerate}
\end{fwremark}

\begin{fwremark}[Hours from different regimes]
The mean and the spread of $F^{*}$ change with season, reservoir levels and the period.
Suppose that hours fall into regimes $h$, each with its own $\mu_h$, distribution of $\varepsilon$ and slope $b_h$, and that Assumption~\ref{ass:dist} holds within each regime.
Then Propositions~\ref{prop:tobit} to~\ref{prop:threshold} hold regime by regime, and the pooled margins are averages,
\begin{equation*}
s = E_h[s_h], \qquad
E[\Delta p] = E_h[s_h\,m_{c,h}], \qquad
\frac{\partial E[\Delta p]}{\partial x} = \theta\,E_h[b_h\,s_h].
\end{equation*}
The pooled distribution of $F^{*}$ is a mixture, which need not be log-concave or normal, so the closed forms apply within regimes and not to the pooled hours.
The outage effect then differs between regimes that differ in $s_h$, as the Wald test of Section~\ref{sec:outages} finds across periods.
\end{fwremark}

\begin{fwlemma}[Telescoping over borders]\label{lem:network}
In zonal NTC coupling without loss factors, ramping limits or allocation constraints, the price difference between adjacent zones $j$ and $k$ is
\begin{equation*}
p_k - p_j = \nu_{jk} - \nu_{kj},
\end{equation*}
where $\nu_{jk} \ge 0$ is the multiplier of the limit from $j$ to $k$.
For zones $A$ and $B$ joined by a path of borders $A = z_0, z_1, \dots, z_m = B$,
\begin{equation}
p_A - p_B = \sum_{i=0}^{m-1} \bigl(p_{z_i} - p_{z_{i+1}}\bigr),
\end{equation}
and every term is a signed border shadow price.
\end{fwlemma}

\begin{proof}
\step{1} The first statement is the first-order condition for the flow on one border, as in the Remark on the multiplier reading in \ref{app:readings}.
\step{2} In the sum, each intermediate price $p_{z_i}$ with $0 < i < m$ appears once with a plus sign and once with a minus sign, so the sum telescopes:
\begin{equation*}
\sum_{i=0}^{m-1} \bigl(p_{z_i} - p_{z_{i+1}}\bigr) = p_{z_0} - p_{z_m} = p_A - p_B .
\end{equation*}
\step{3} By Step 1, each term $p_{z_i} - p_{z_{i+1}}$ is a signed border shadow price.
\end{proof}

If no border on a path binds, $p_A = p_B$.
If $p_A \ne p_B$, some border on every path binds, so some cut between $A$ and $B$ binds.
Terms of opposite sign can cancel in part.
Under flow-based coupling (from 30 October 2024), the gap is a sum of shadow prices of network elements weighted by power transfer distribution factors (PTDFs).
The per-border reading then no longer holds.

\subsection{Readings}\label{app:readings}

\begin{fwremark}[Reading as a multiplier]
Coupling solves the welfare-maximising transport problem with the constraints
\begin{equation*}
F \le K^{+}, \qquad -F \le K^{-},
\end{equation*}
with multipliers $\nu^{+}, \nu^{-} \ge 0$.
The zonal prices are the multipliers of the balance constraints.
The first-order condition for $F$ is
\begin{equation*}
p_S - p_N = \nu^{+} - \nu^{-}.
\end{equation*}
By complementary slackness at most one multiplier is positive.
Hence $\Delta p$ is the shadow price of the binding capacity, and by Lemma~\ref{lem:shadow}
\begin{equation*}
\nu^{+} = b\,(F^{*}-K^{+})^{+}, \qquad \nu^{-} = b\,(-K^{-}-F^{*})^{+}.
\end{equation*}
\end{fwremark}

\begin{fwremark}[The gap as a call option]
The gap $\Delta p = b\,(F^{*}-K^{+})^{+}$ is the payoff of $b$ call options on the unconstrained flow with strike $K^{+}$, and $E[\Delta p] = b\int_t^{\infty} S(v)\,dv$ (Proposition~\ref{prop:tobit}) is their undiscounted value, which in the normal case is the call formula for a normal underlying (the Bachelier formula).
The delta of this value is $b\,s$ (Proposition~\ref{prop:mm}), and in the normal case a more variable unconstrained flow, from wind or inflow, raises the expected gap at the same mean flow (Corollary~\ref{cor:normal}).
An outage changes the moneyness of the option, which moves both the probability of exercise $s$ and the payoff given exercise $m_c$, while a common gas scale multiplies the payoff and leaves the moneyness unchanged.
Valuing transmission capacity as an option on the price difference between locations goes back at least to \citet{Deng2001}, and here the same structure separates the two margins.
\end{fwremark}

\bibliographystyle{elsarticle-harv}
\bibliography{references}

\clearpage


\section*{Supplementary material}

# Supplementary material for
## Supply losses and fuel costs move different margins of Nordic zonal price gaps


My Thi Diem Phan[1], Hoai Phuong Ha[1] and Dat Thanh Nguyen[2]

[1]Department of Computer Science, UiT The Arctic University of Norway, Tromsø, Norway
[2]Faculty of Medicine, University of Oslo, Oslo, Norway


## S1 Supplementary materials and methods

### S1.1 Data and sample

The hourly panel behind every analysis of the main text is built from the sources below. Day-ahead prices come from the ENTSO-E Transparency Platform (ENTSO-E, 2026) for the five Norwegian and four Swedish zones, Finland, the two Danish zones and Germany, from 1 January 2015 to 11 November 2026 (Table S1). The German zone was split from Austria in October 2018, and the earlier series of the German-Austrian-Luxembourg zone (DE-AT-LU) and the later series of the German-Luxembourg zone (DE-LU) are kept apart rather than joined. Prices in 15-minute steps are averaged to hourly values, so that the whole sample has one resolution. All timestamps are in UTC, while the periods P0-P4 are defined by quarters in local time. The analysis sample ends on 29 October 2024, the day before flow-based market coupling started, and the later period is only described. The quarter 2024Q4 is left out of the period means because coupling changed in the middle of it.

Hourly actual total load by zone comes from ENTSO-E and enters only the exposure measures of Sections 6 and 7 of the main text. Duplicate points must agree, the finest resolution of each hour is used, and an hour counts as missing unless every sub-hourly point of that resolution is present, with no filling. Annual load is 83-89 TWh in SE3, 15-17 TWh in SE2 and 35-39 TWh in NO2, and at most 48 hours a year are missing in any zone. Scheduled exchanges, which the congestion rent needs, start at the end of 2017, so the rent is computed from 2018. The daily TTF close is the front-month futures price at the close, available from December 2017, and the daily gas fits of Section 5 of the main text use the most recent close before the day-ahead auction of each day.

### S1.2 Congestion rule and border check

We check how often a price gap above the threshold $c_0 = 0.005$ EUR/MWh coincides with a full line. Hourly day-ahead prices before the 15-minute market lie on a 0.01 EUR/MWh grid, so the rule counts every non-zero gap. The seven north-south borders of the paper are SE2-SE3, SE1-SE2, NO1-NO2, NO5-NO2, NO3-NO1, NO3-NO5 and NO4-NO3, each named in the direction of its main flow. For each of them we compare the price rule with an indicator of scheduled exchange at offered capacity, from 2018 to the start of flow-based coupling, in the direction given by the sign of the gap. Figure S3 reports, for the hours with a price gap, the share in which the line is at capacity, together with the distribution of all hours by size of the gap. On NO3-NO1 and NO3-NO5 the offered capacity data are unusable, so the shares for these two borders should be read with caution. The congested share by period at thresholds of 0.005, 0.1, 1 and 5 EUR/MWh is in Table S2, and the zone prices and border shares there use the two periods of Figure S1. The quarterly shares and mean gaps in congested hours behind Table 1 of the main text are shown in Figure S2.

### S1.3 Outage data and identification

The forced-outage series and the tests of the identifying assumption are built as follows. Plant owners report unavailable capacity at reactor and generator level, and each level has missing reports, so for each reactor

and hour we take the larger of the two reported losses. Forced and planned unavailability are kept apart and summed over the SE3 reactors. Because day-ahead prices are set around noon for the next day, a forced outage counts only from the first delivery day after it became known. Planned unavailability is known in advance and needs no such rule.

The identifying assumption is stated in Section 3.3 of the main text. To test it, we regress forced and planned unavailability on the temperature and wind variables with the same fixed effects (Figure S4a, b). The daily event-time profile of Figure 3d of the main text uses indicators for each day from seven days before to ten days after the start against the day before, and we estimate it also for forced and planned unavailability (Figure S4c, Table S5). The 94 events, each a forced loss of at least 400 MW at one reactor lasting at least 24 hours, with losses less than a day apart merged, are listed in Table S3, and they come from the ENTSO-E unavailability reports only.

### S1.4 Further checks of the outage effect

The main regression is repeated under other choices, with the specification of Table 2, column 4, of the main text unless stated (Figure S5, Table S4). Counting only reactor-hours with at least 300 or 400 MW unavailable leaves the effects almost unchanged, at 6.4 EUR/MWh on the gap and 8.4-8.5 percentage points on the share per GW. Swedish solar forecasts exist only from December 2021, so the solar control is tested on that sample, with and without solar. The capacity-based measure from 2018 is described in Section 4 of the main text. Shifting the outage series seven days earlier or later removes the effect on the SE3 price. The comparison with Lundin (2026) for the SE3 price in 2021-2024 uses SE3 wind and temperature controls, planned unavailability and the same fixed effects, while his outage events come from urgent market messages, so the estimate is a comparison rather than a re-estimate of his model.

### S1.5 Event comparison

The event comparison sets the gap during each forced outage event against the same hours of the week in the seven days before and the seven days after it, leaving out hours of other forced outages. The summary is the hour-weighted mean of the event changes. To judge chance, we draw 1,000 sets of placebo windows with the same durations, with each placebo start in the same calendar month and the same period P0-P3 as the first affected hour of the event, and with no forced-event hour inside a placebo window. Six events have no candidate placebo start under this rule. The pre-set criterion is that the hour-weighted change is positive and above the 95th placebo percentile. Under this rule the hour-weighted change of 5.19 EUR/MWh lies at the 95.0th percentile, against a 95th placebo percentile of 5.18 EUR/MWh, and with placebo starts within 90 days of each event it lies at the 82.8th percentile. Figure S7a shows the event changes by gas regime and by crisis period with placebo bands and percentiles from this rule, and the bands of the low-gas and non-crisis groups are narrow because their placebo windows come only from the same calm periods as their events, in which the gap moves little.

To see which margin drives the change, the pooled change, that is, the change in the mean gap over all event and baseline hours together, is split into four parts. These are a share part (the change in the congested share times the baseline gap in congested hours), a gap part (the baseline congested share times the change in that gap), their interaction and a remainder from uncongested hours, which is zero at $c_0$. Figure S7b shows the split with and without event E045, a Ringhals 2 outage of 3,025 hours from 22 December 2018 with little congestion and only 308 baseline hours, which carries a large weight in the pooled change because of its length.

### S1.6 Per-period effects, proximity to binding, Tobit and moment check

We use three further models to see how the outage effect varies and whether a censored model changes it, and a moment check of the model. The per-period model replaces forced unavailability with its interactions with indicators for P0-P3, keeping one coefficient for the controls, and a Wald test with the cluster covariance asks whether the four effects are equal (Figure S6a, b). The proximity measure, a proxy for how close the

border is to binding, is the congested share in the previous month, computed over its hours with no forced SE3 outage, so that a long outage across months cannot raise it mechanically. The effect per GW then varies linearly with this measure, centred on its mean, and a second fit adds an interaction with the World Bank gas price in EUR/MWh. A third fit replaces the linear term with $\phi(\Phi^{-1}(s_{\text{lag}}))$, the term that Proposition 2 of the main text implies, with the previous-month share $s_{\text{lag}}$ clipped to $[0.005, 0.995]$. Months whose previous month has no outage-free hour drop out, which removes 6,502 hours. For the gap, the proximity slope is 12.0 (7.4) EUR/MWh per GW for each unit of the previous-month share, which cannot be distinguished from zero, and when the gas interaction is added the two terms cannot be separated.

The Tobit model treats the positive part of the SE3-SE2 gap as censored at zero, with the regressors and fixed effects of the main specification and a log scale that varies by calendar year (Figure S6c, d). Averaged over all hours, it gives a total effect of 2.95 (0.52) EUR/MWh per GW and an effect on the share of 5.81 (0.93) percentage points per GW. The linear probability model remains the main model for the share, because the identity in the main text needs no distributional assumption.

Propositions 2 and 3 of the main text tie the outage effect on the mean gap to the effect on the share,

$$\frac{\partial E[\Delta p]/\partial x}{\partial s/\partial x} = \frac{b\theta\, s}{\theta\, r\, s} = \frac{m_c}{r\, e},$$

where $r$ is the hazard rate and $e$ the mean excess of the unconstrained flow at the capacity (Appendix A of the main text). By fact (G3) of Appendix A, $r\,e \leq 1$, so for every log-concave distribution

$$J \equiv \frac{\partial E[\Delta p]}{\partial x} - m_c\, \frac{\partial s}{\partial x} = s\, \frac{\partial m_c}{\partial x} \geq 0.$$

In the normal case, $r\,e = \lambda(z)\big(z + \lambda(z)\big)$ with $z = \Phi^{-1}(s)$, so the share effect and the two moments $s$ and $m_c$ predict the effect on the mean gap.

We take the effects from the two linear regressions of Section 4 of the main text (Table 2, column 4) and the moments from the same 85,918 hours, $s = 0.200$ and $m_c = 58.78$ EUR/MWh. Each difference below is the coefficient of $|\Delta p| - R \cdot 1\{\text{congested}\}$ on forced outages, for the ratio $R$ named, so its standard error, clustered by month of the sample, comes from one regression. For each period the outage effect is split by period in one regression, and $R$ uses the moments of that period. Because P1 has 24 month clusters and P3 has 10, we also give $p$-values from a wild cluster restricted bootstrap with six-point weights and 9,999 draws, in brackets. Table S7 reports four versions of the check.

- The distribution-free version is $J$, which is non-negative for every log-concave distribution.

- The normal version is the difference between the estimated effect on the mean gap and the effect that a normal with the moments of the hours predicts.

- The version normal by month uses one normal per month, with $\sigma$ fixed and $b$ varying by month as Assumption A4 implies, and weights the months by their hours.

- The version normal by month with regression weights is the same, with each month weighted as in the regression, by the variance of forced outages in the month after the fixed effects and controls are removed.

The distribution-free restriction $J \geq 0$ is not rejected in any period. The normal restrictions are not rejected pooled or in P0, P2 and P3, and they are rejected in P1, also by the bootstrap and with the months weighted as in the regression. In P1 the effect on the mean gap is too large for the share effect under a normal, as the data give $r\,e = 0.24$, against 0.74 for a normal at $s = 0.295$. The same row shows that the gap in congested hours rose with outages in P1, while in the other periods and pooled this part of the effect is not distinguishable from zero. A version with one normal per month and $b$ fixed instead of $\sigma$ predicts 2.22 EUR/MWh per GW pooled and is rejected, as Assumption A4 leads one to expect. The check does not reject the log-concave model in any period, and it rejects the normal closed forms in P1.

### S1.7 Gas tests

The gas tests check the prediction that, under a common gas scale of both supply curves, gas leaves the congested share and the gap relative to the price level unchanged. The daily fits regress the congested share, $\ln(m_c/\bar{p}_c)$, $\ln m_c$ and $\ln \bar{p}_c$ on the log of the daily TTF close, with month-of-sample and day-of-week fixed effects, reservoir deviations and daily mean, minimum and maximum temperature, and errors clustered by month of the sample. Here $\bar{p}_c$ is the mean price of the two zones in the congested hours of the day, and days without a congested hour drop out of the $m_c$ fits. The monthly fits use the World Bank gas price, with and without year effects, and with Newey-West errors (Figure S8a, b). Monthly gas moves with season, demand and reservoirs, so these fits cannot separate gas from them. Figure S8c reports the outage effect on the share in months with a World Bank gas price above and below its 2015-2024 median, 11.9 against 5.3 percentage points per GW, a difference that is imprecise. Columns (5) and (6) of Table S4 add to the gap regression an interaction with the same high-gas months, for 2015-2024 and for 2021-2024.

The within-month test has little power for the share, because over the rise of gas from P0 to P2, about 1.5 log points, the within-month interval for SE3-SE2 allows changes in the share from about $-13$ to $+48$ percentage points. Proposition 5 of the main text gives a further test, since it predicts that gas lowers the share of mildly congested hours, with a gap above $c_0$ but at most $c$, because a steeper supply curve lifts their gap above $c$. For $c = 5$ EUR/MWh this share falls by 0.52 (2.56) percentage points per log point of gas for SE3-SE2 and by 4.07 (4.65) for NO2-NO4, with the predicted sign but not distinguishable from zero.

Appendix A of the main text writes trade with the continent as a three-node model, in which the southern price is the median of the price with full import, the outside price and the price with full export. We check its first two implications with the German price as the outside price. With the German price (DE-AT-LU to 30 September 2018 and DE-LU after), SE3 is below it in 65.9 % of the hours of the outage sample, equal to it in 14.1 % and above it in 20.0 %. The share of hours below rises from 56.2 % in P0 to 63.7, 80.9 and 78.2 % in P1, P2 and P3. Without conditioning on the state, each GW of forced outage changes the share of hours that are below and not congested by $-7.55$ (1.82) percentage points, below and congested by 1.53 (1.10), equal and congested by 4.47 (1.04), equal and not congested by $-0.05$ (0.96), above and congested by 2.51 (0.83) and above and not congested by $-0.91$ (1.46). The three congested states add up to the effect on the congested share. The signs agree with the three-node model, in which an outage moves hours out of the state below and not congested into congested states, among them equal and congested, because the outage also moves the state. The state of the same hour is therefore an outcome of the outage, and a split of hours by that state does not test the first implication of the model. The same pattern holds on the DE-LU hours alone, and the sizes are not compared with the model, which is not calibrated. Within months, the gas test has no power for these states. Per log point of gas, the share of hours below changes by $-1.25$ (8.30) percentage points and the share equal by 2.99 (4.63). Of the share response of 11.7 (10.2), the joint state below and congested accounts for 12.8 (9.0) and the state equal and congested for $-0.2$ (3.8), so the point estimate lies in hours with SE3 below the German price, and none of these coefficients is distinguishable from zero.

In the three-node model, gas can move the share only in hours in which the outside market sets the southern price, so the share would not respond in hours in which the export links of SE3 and SE4 to Denmark and Germany are already full. An hourly linear probability model of the SE3-SE2 congested indicator on the log auction gas price, with hour, day-of-week and month-of-sample effects, the daily controls and errors clustered by month, tests this in those hours. An export link counts as full when the foreign price exceeds the Swedish price by more than $c_0$, and the links to Poland and Lithuania are not checked, because their prices are not in the panel. In the hours with all checked links full, a third of the hours with a gas price, the SE3-SE2 share rises by 24.8 (12.2) percentage points per log point of gas, against 11.7 (10.0) in all hours. This is not what the export channel predicts. The comparison is not a valid test, however, because it selects hours by a price state that gas itself moves.

### S1.8 Congestion rent and exposure

Rent and exposure turn the two margins into money for the border SE2-SE3 and the pairs SE3-SE2 and NO2-NO4. The hourly congestion rent of a border is the price gap times the net day-ahead scheduled exchange towards the dearer zone, from 2018 to the start of flow-based coupling, and it is a transfer to the TSOs. The exposure of southern load is the positive part of the gap between the southern and the northern zone, set to zero at or below $c_0$, times the hourly load of the southern zone. It is what southern load pays above the northern price, at realised prices, and it is neither a welfare loss nor a counterfactual. Over a period, each measure equals the hours times the share, the mean gap in congested hours and the gap-weighted flow or load in those hours, so log changes between periods split exactly into these factors. Table S6 gives the rent on each north-south border by period and the rows with the share, the gap in congested hours or both held at their P0 level, which are accounting rows and not effects of nuclear closures or of gas. The rent starts in 2018 and the exposure in 2015, so the two P0 bases differ. NO2 and NO4 share no border, so the pair has no congestion rent.

### S1.9 Norway

The Norwegian checks that the main text only summarises are collected here (Figure S9). The hydro imbalance of a week is the capacity-weighted deviation of reservoir filling from its 2015-2024 weekly median in the south (NO1, NO2, NO5) minus that in the north (NO3, NO4). A week is balanced when the absolute imbalance lies in the lowest third of its distribution, and the comparison of balanced weeks before and after December 2020 uses 90 % intervals from a four-week moving-block bootstrap with 2,000 draws. Figure S9a gives these comparisons for the secondary pairs NO1-NO3 and NO2-NO5, in balanced weeks, in balanced weeks with low or high gas after December 2020, in January-April 2021 against January-April 2015-2020 (same season), and in weeks with both reservoirs within 5 percentage points of normal.

Export capacity losses on NordLink and North Sea Link are periods of at least 24 hours in which the offered export capacity of NO2 falls to half or less of its median over the previous seven days. Each loss is compared with the same hours of the week before and after. During these losses the NO2-NO4 share barely moves, by $-0.1$ and $-0.9$ percentage points, while the gap in congested hours falls by 13.9 EUR/MWh across the 57 NordLink events and by 9.8 EUR/MWh across the 8 North Sea Link events (Figure S9b, c). These are hour-weighted means of the event changes, without standard errors. Within the same month and hour of the day, NO2-NO4 is congested 4.1 (1.2) and 4.6 (1.1) percentage points more often when NordLink is 50-95 % or at least 95 % used than when it is under 50 % used. Its gap is then 26.1 (4.3) and 17.0 (2.6) EUR/MWh higher (Figure S9d, e). This is an association, not an effect, because scheduled NordLink exports respond to prices.

# Supplementary Figures

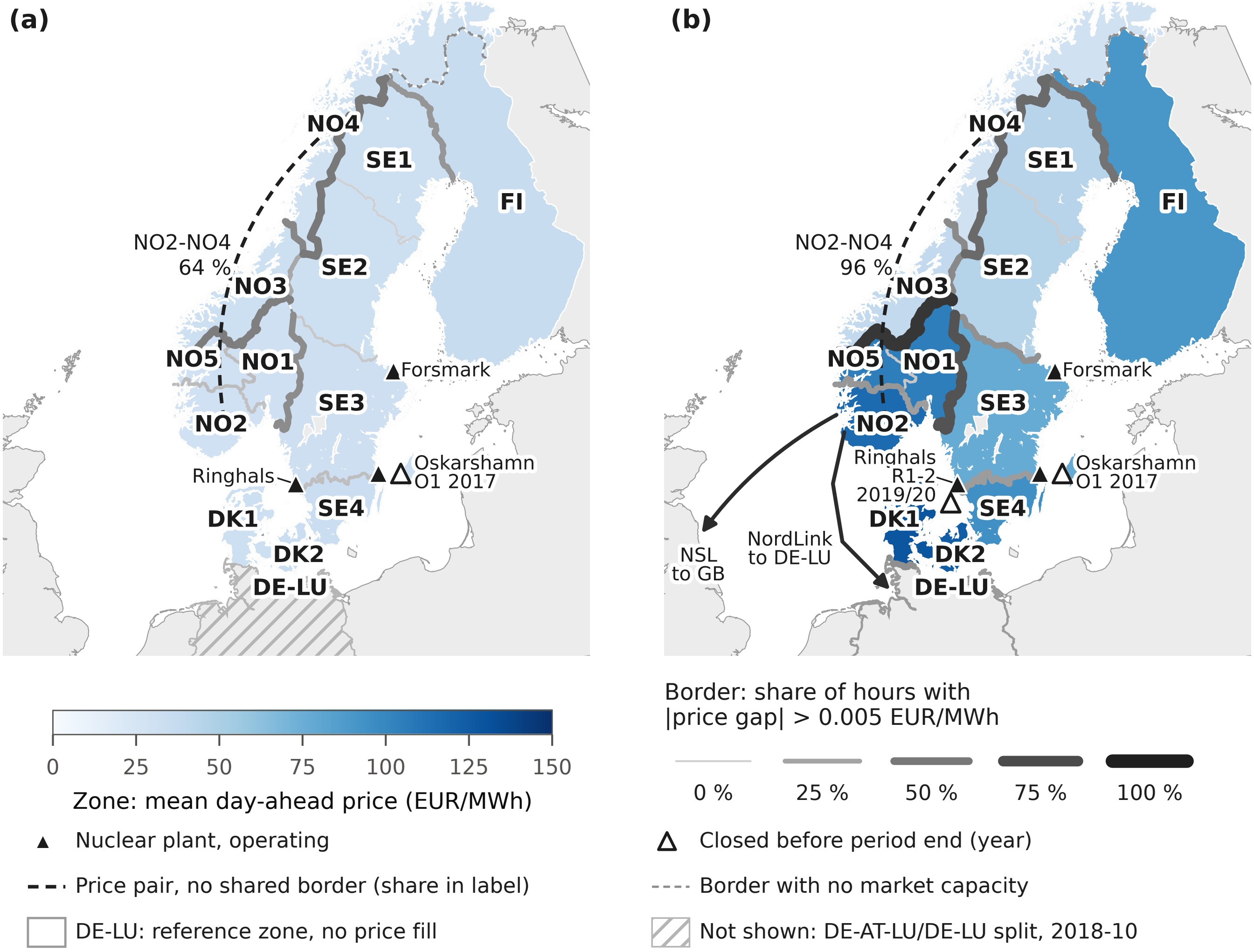


Figure S1: Nordic zone prices and congested shares. (a) 2015Q1-2019Q2 (P0). (b) 2021Q3-2024Q3 (P2 and P3). Zone colour gives the mean day-ahead price on one scale for both panels, and border width and shade give the share of hours with an absolute gap above $c_0$, with NO2-NO4 drawn as an arc because the zones share no border. Numbers are in Table S2. Swedish zone outlines are approximate, built from area-concession data of Energimarknadsinspektionen (CC0 1.0) with each concession assigned to the bidding zone that holds most of its area. Other zone outlines come from Natural Earth and the Norwegian Water Resources and Energy Directorate.

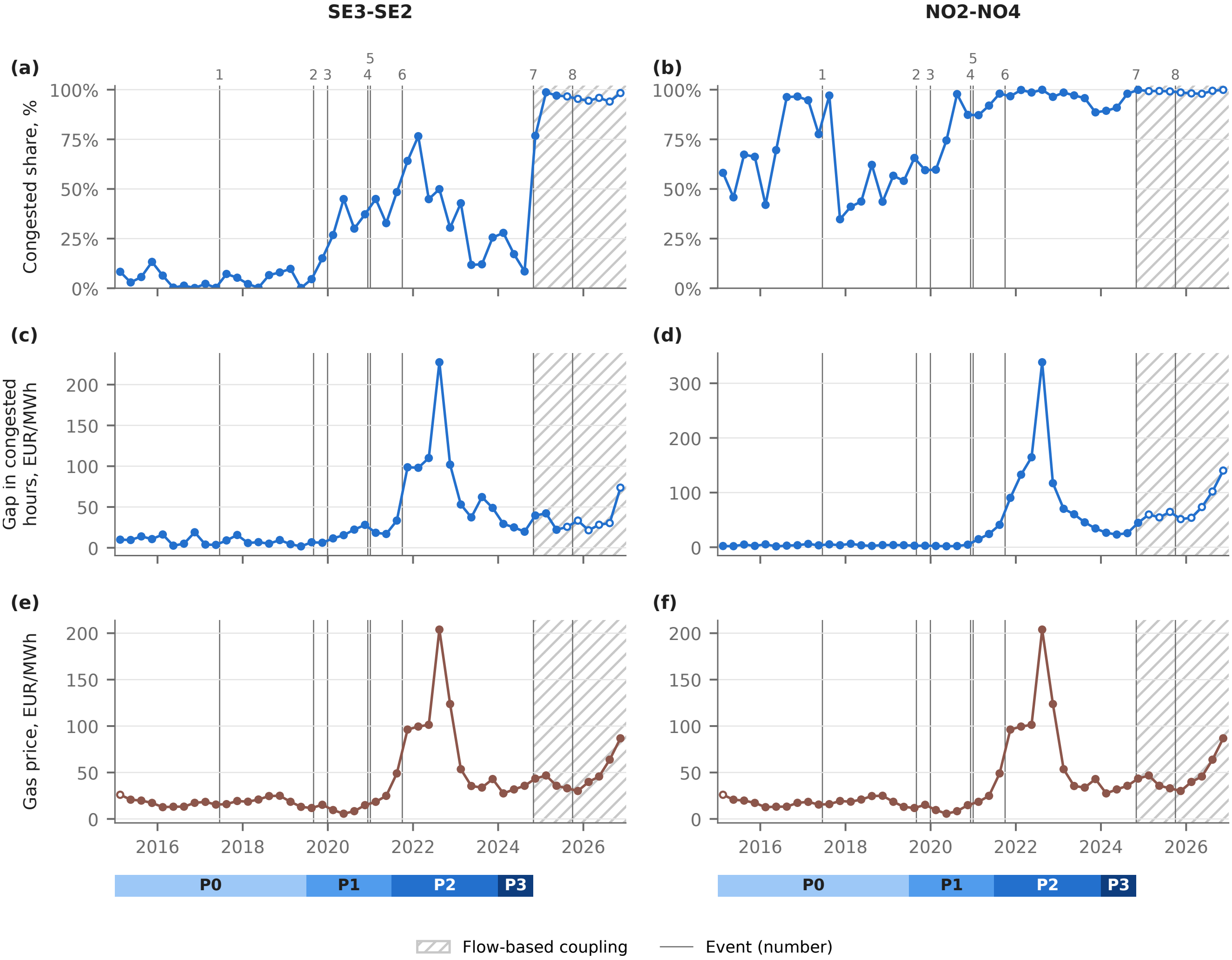


Figure S2: The two margins and the gas price by quarter, 2015-2026. (a, b) Congested share. (c, d) Mean gap in congested hours. (e, f) World Bank gas price. Left column SE3-SE2, right column NO2-NO4. Vertical lines mark eight events, numbered in time order: 1 Oskarshamn 1 shut down (17 June 2017), 2 Ringhals 2 coast-down (from September 2019), 3 Ringhals 2 shut down (30 December 2019), 4 NordLink market start (9 December 2020), 5 Ringhals 1 shut down (31 December 2020), 6 North Sea Link start (1 October 2021), 7 flow-based market coupling (30 October 2024) and 8 15-minute day-ahead market time unit (1 October 2025). Hatching marks flow-based coupling, and open markers mark quarters with 15-minute prices or, for gas, months before the series follows TTF.

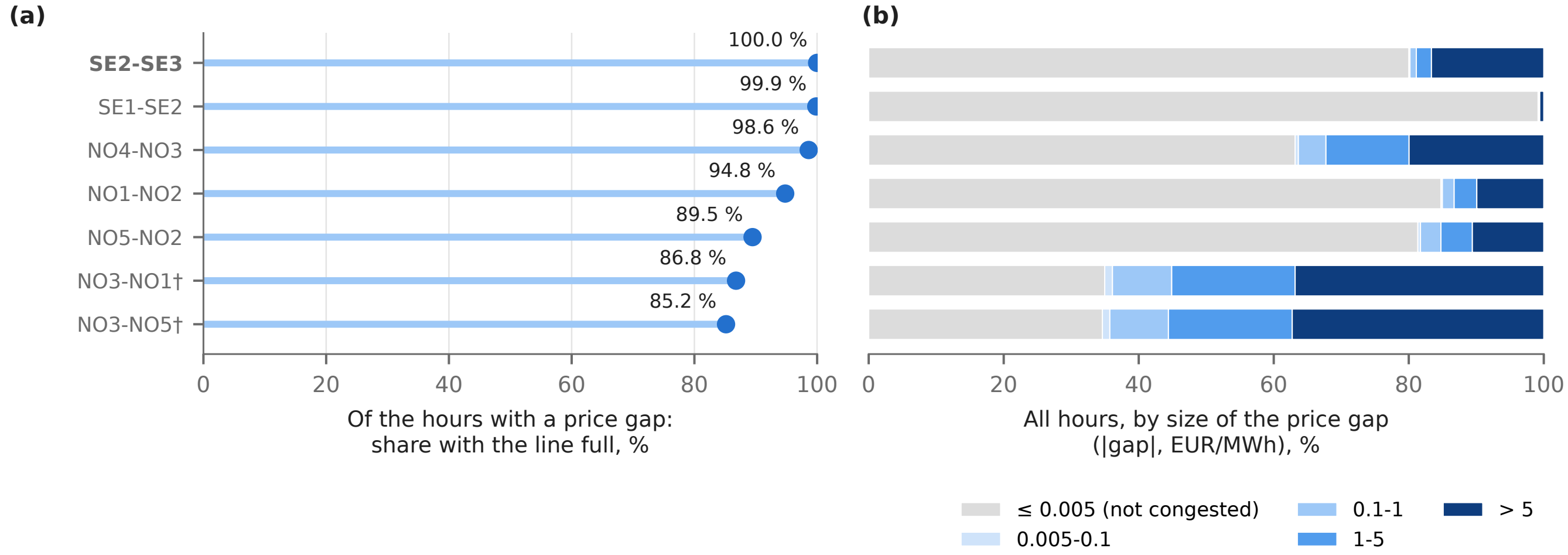


Figure S3: The price rule against a full line on the seven north-south borders, 2018 to 29 October 2024. (a) Of the hours with a price gap above $c_0$, the share in which scheduled exchange is at offered capacity. (b) All hours by size of the absolute price gap. Borders marked with a dagger have unusable capacity data.

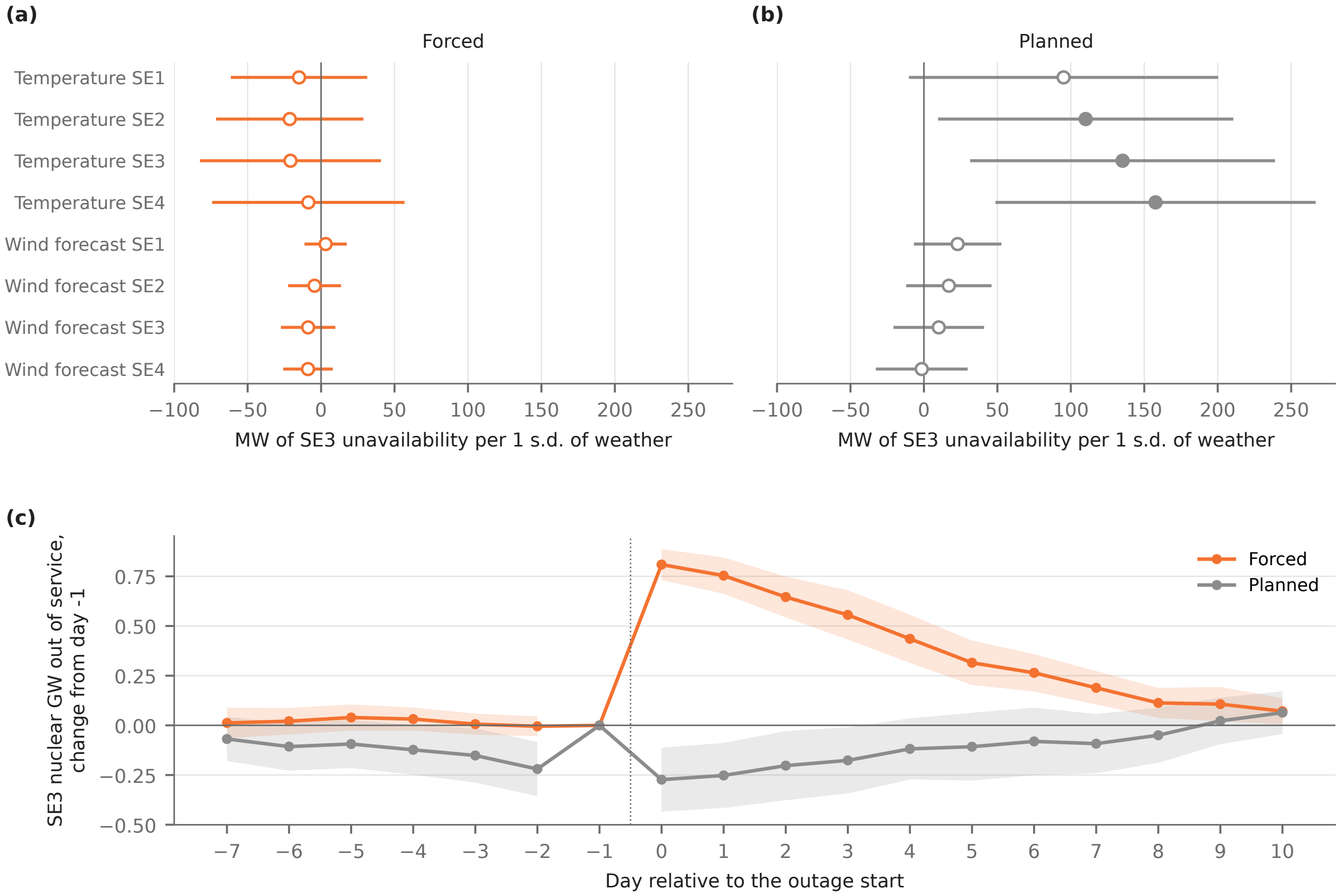


Figure S4: Tests of the identifying assumption. (a) Forced and (b) planned SE3 unavailability on temperature and on wind forecasts in SE1-SE4, in MW per standard deviation, with hour, day-of-week and month-of-sample fixed effects. (c) Forced and planned SE3 unavailability by day relative to the start of the 94 outage events, against the day before. The joint pre-test for the congested share over days $-7$ to $-2$, a series shown in Figure 3d of the main text, gives $p = 0.42$. In (a) and (b), filled markers mark estimates whose 95 % interval excludes zero, and open markers the others. Intervals and bands are 95 %, clustered by month of the sample.

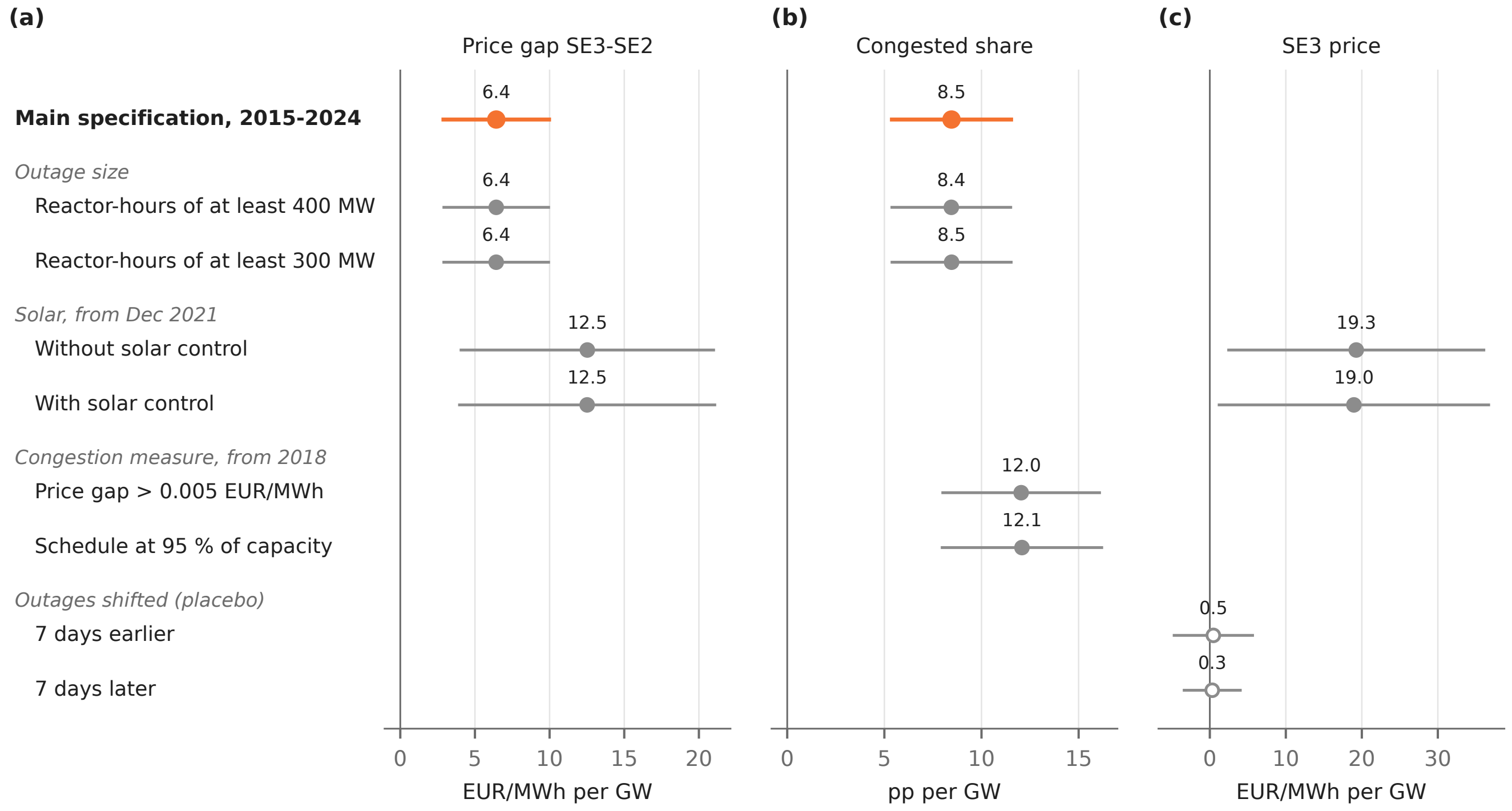



Figure S5: Further checks of the outage effect, per GW. (a) Absolute SE3-SE2 gap. (b) Congested share. (c) SE3 price. Rows give the main specification, minimum outage sizes per reactor-hour, the sample from December 2021 with and without a solar control, the price-based and capacity-based congestion measures from 2018, and the outage series shifted by seven days. Intervals are 95 %, clustered by month of the sample.

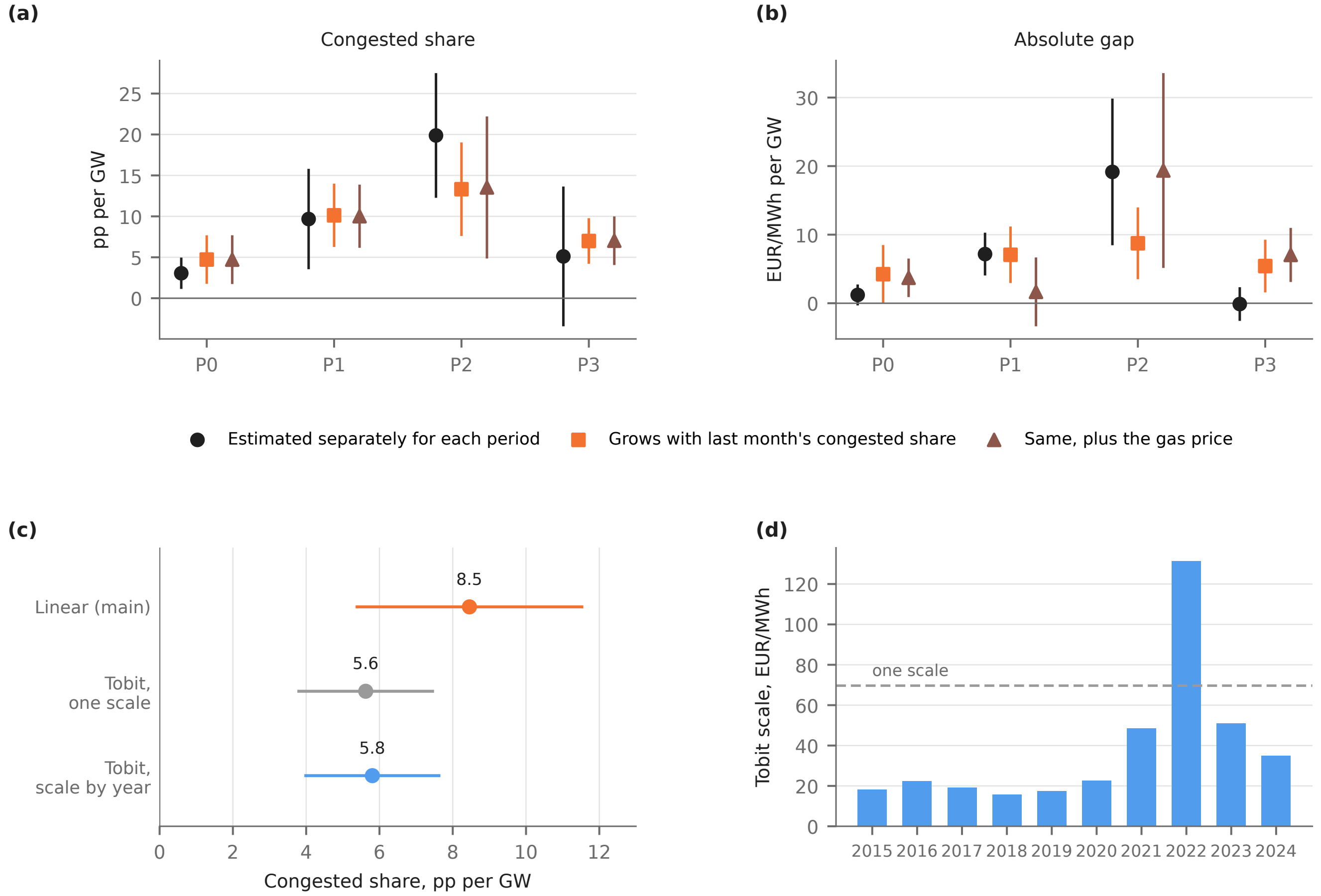


Figure S6: Model checks of the outage effect. (a) Effect per GW on the congested share and (b) on the absolute gap, from three models, namely separate effects by period, an effect linear in the previous month's congested share, and the same with the gas price added. (c) Effect on the congested share from the linear model and from Tobit models with one scale and with a scale by year. (d) The yearly Tobit scale. Intervals are 95 %, clustered by month of the sample.

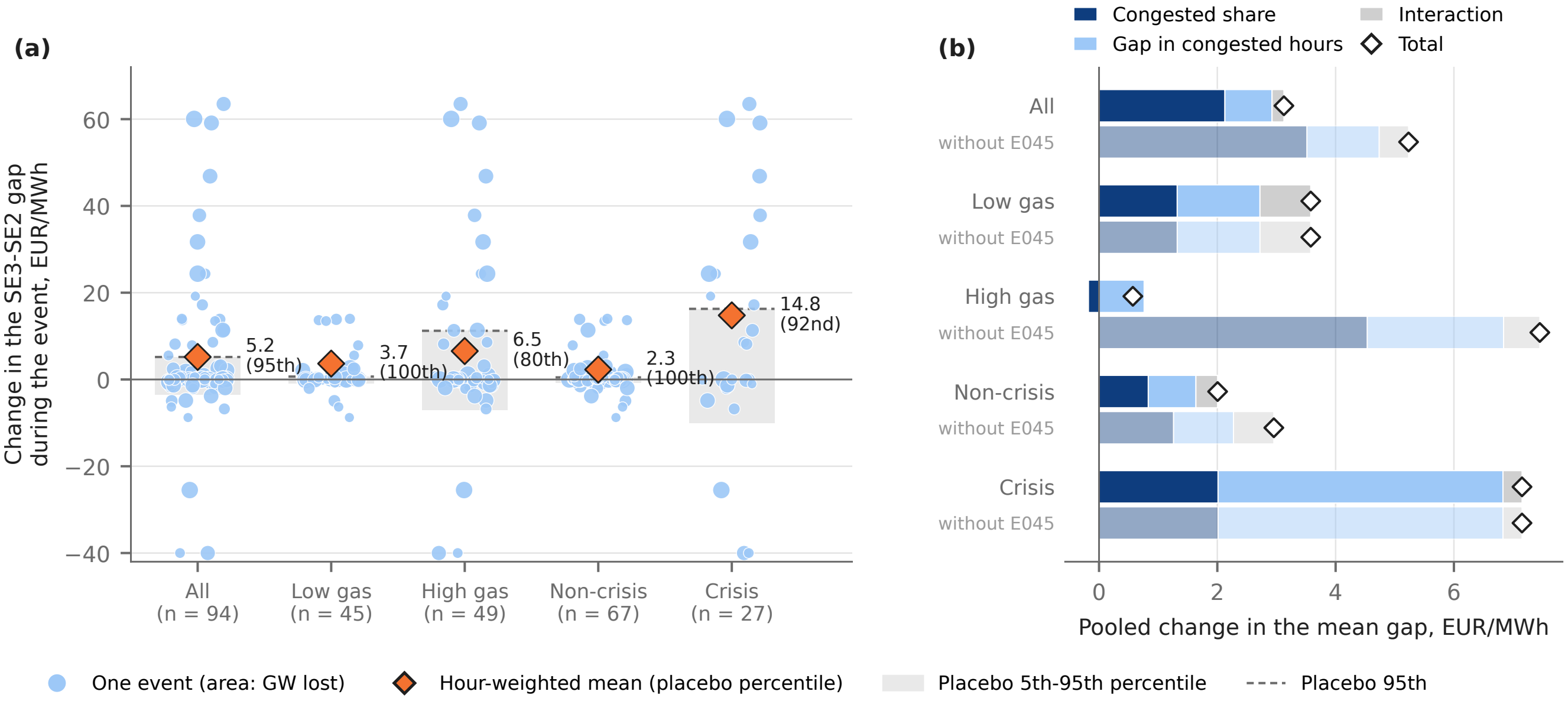



Figure S7: Event comparison of forced SE3 outages. (a) Change in the absolute SE3-SE2 gap during each event against the same hours of the week before and after, by group. High gas means a World Bank gas price above its 2015-2024 median, and crisis means P2 (2021Q3-2023Q4). The panel also shows the hour-weighted mean, its placebo percentile and the 5th-95th percentile band of placebo windows from the same calendar month and the same period, the rule of the main text (Section S1.5). (b) The pooled change in the mean gap over all event and baseline hours, split into a share part, a gap part and their interaction, with and without event E045.

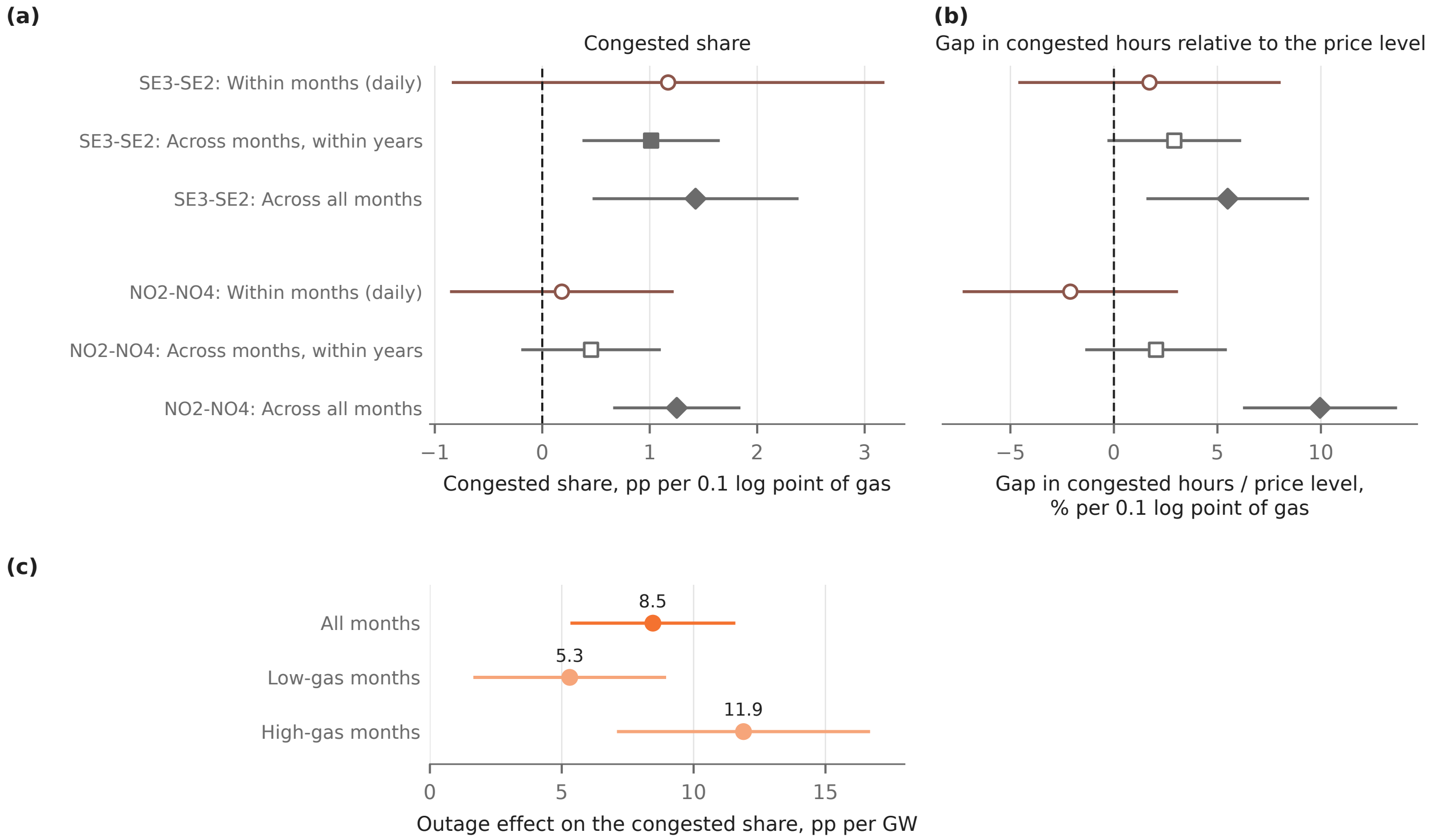


Figure S8: Gas within and across months. (a) Slope of the congested share on gas and (b) of the gap in congested hours relative to the price level, per 0.1 log point of gas (about 10 %), within months (daily TTF), across months within years and across all months (monthly World Bank price). (c) Effect per GW of forced outage on the SE3-SE2 congested share in all months and in months with a World Bank gas price below and above its 2015-2024 median. Squares and diamonds mark the fits across months, and circles the fits within months. In (a) and (b), filled markers mark estimates whose 95 % interval excludes zero, and open markers the others. Intervals are 95 %.

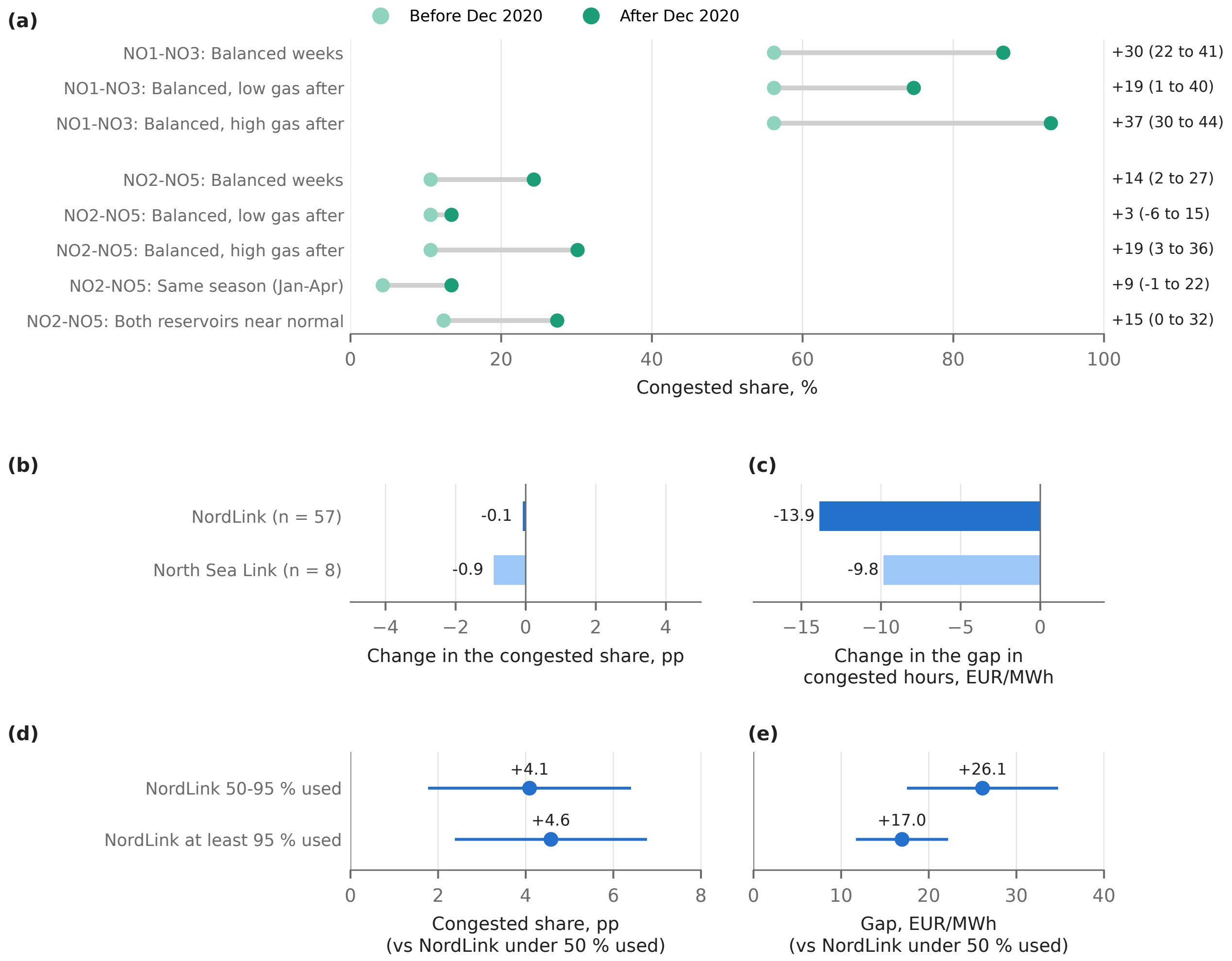


Figure S9: Further Norwegian results. (a) Congested share before and after December 2020 in comparable hydro conditions for NO1-NO3 and NO2-NO5, with differences and 90 % block-bootstrap intervals (rows as in Section S1.9). (b) Change in the NO2-NO4 congested share and (c) in its gap in congested hours during export capacity losses on NordLink and North Sea Link. (d) NO2-NO4 congested share and (e) gap by NordLink use, against hours with NordLink under 50 % used, within the same month and hour, with 95 % intervals.

# Supplementary Tables

Table S1: Data sources, one row per dataset, with data to 11 November 2026. ENTSO-E data come from the Transparency Platform, where they are published under Commission Regulation (EU) No 543/2013 and reused under the platform Terms of Use (2023), with the platform cited as the source. Physical flows, offered capacity and transmission unavailability are also on the ENTSO-E list of data available for free re-use under CC BY 4.0.

| Dataset | Provider | Terms | Period and zones | Resolution, unit |
| --- | --- | --- | --- | --- |
| Day-ahead prices | ENTSO-E | ENTSO-E Terms of Use (see caption) | 2015-01-01 to 2026-11-11 23:00 UTC; NO1-5, SE1-4, FI, DK1-2, DE-AT-LU, DE-LU | 60 min (15 min from 2025-10-01; NO also from 2025-02-20), EUR/MWh |
| Physical flows | ENTSO-E | ENTSO-E Terms of Use (see caption) | 2015 to 2026-11-11; 33 borders | 60 min, MW |
| Offered capacity | ENTSO-E | ENTSO-E Terms of Use (see caption) | 2015 to the flow-based start (2024-10-29 23:00 UTC); borders with data | 60 min, MW |
| Scheduled exchanges | ENTSO-E | ENTSO-E Terms of Use (see caption) | Data from 2017-12-31 (DK borders 2017-12-14) to 2026-11-11; 33 borders | 60 min, MW |
| Transmission unavailability | ENTSO-E | ENTSO-E Terms of Use (see caption) | 2015 to 2026-11-11; 33 borders | event intervals |
| Generation unavailability | ENTSO-E | ENTSO-E Terms of Use (see caption) | 2015 to 2026-11-11; SE3 and FI | event intervals, MW |
| Actual nuclear generation | ENTSO-E | ENTSO-E Terms of Use (see caption) | 2015-2024 for SE3 and FI; SE3 data only from 2021-12-14 | 60 min (FI 15 min from 2023-05-21), MW |
| Natural gas, Europe (monthly gas) | World Bank, Pink Sheet "CMO Historical Data Monthly" | CC BY 4.0 (World Bank Terms of Use for Datasets) | 2015-01 to 2026-10 (release of 2026-11-03) | monthly, USD/mmbtu, converted to EUR/MWh |
| EUR/USD exchange rate | European Central Bank data API (EXR `M.USD.EUR.SP00.A`) | ECB reuse terms, source cited | 2015-01 to 2026-10 | monthly average |
| TTF daily close (within-month gas tests) | Yahoo Finance, ticker TTF=F, via yfinance | Yahoo Finance terms: not redistributed (download script only) | 2017-12 to 2025-12 | daily close, EUR/MWh |
| Day-ahead wind and solar forecasts | ENTSO-E | ENTSO-E Terms of Use (see caption) | 2015 to 2026-11-11; SE1-SE4 | 60 min (15 min from 2025-11-24), MW |
| Temperature (2 m) | Open-Meteo Historical Weather API | CC BY 4.0, non-commercial, $<$ 10,000 calls a day | 2015-2024; SE1-SE4 | hourly, °C; daily mean/min/max per local day |
| Reservoir filling, Norway | NVE magasinstatistikk API (biapi.nve.no) | NLOD (Norwegian licence for open government data) | 1995 to latest week; NO1-NO5 | weekly, TWh and % |

*(continued)*

| Dataset | Provider | Terms | Period and zones | Resolution, unit |
| --- | --- | --- | --- | --- |
| Reservoir stored energy | ENTSO-E | ENTSO-E Terms of Use (see caption) | 2015 to 2026-11-11; NO1-NO5, SE1-SE4 | weekly, MWh |
| Land, Natural Earth 1:10m (Figure S1 only) | Natural Earth, `github.com/nvkelso/natural-earth-vector` (commit ca96624a) | Public domain | current | polygons, lon/lat |
| Bidding-zone geometry (Figure S1 only) | Sweden: Energimarknadsinspektionen, "Nätkoncession för område, lokalnät" (ei.se), each concession assigned to the bidding zone of its largest area in the Svenska kraftnät "Nätområden" service; other zones: entsoe-py (GitHub, EnergieID), folder `entsoe/geo/geojson`, commit 29202229 | Sweden: CC0 1.0 (Ei). Other zones: entsoe-py MIT, from Natural Earth and NVE | current zones | polygons, lon/lat (CRS84) |
| Event list | Operator and regulator announcements | - | 2019-2025, plus Oskarshamn 2 (formally closed December 2016) and Oskarshamn 1 (shut down 17 June 2017) | dates (local time, converted to UTC in code) |

Table S2: Zone prices, border shares and thresholds. (a) Mean day-ahead price by zone in the two periods of Figure S1, in EUR/MWh, with DE-LU not shown for the first period, which spans the 2018 split of DE-AT-LU. (b) Share of hours with an absolute gap above $c_0$ by pair in the same periods, in %. (c) Congested share by period at four thresholds, in %, with periods as in Table 1 of the main text. Values can differ by up to 0.2 percentage points from Table 1 of the main text, which averages quarterly shares. Data from ENTSO-E.

**(a)**

| Zone | Mean price (a), EUR/MWh | Mean price (b), EUR/MWh |
| --- | ---: | ---: |
| NO1 | 31.09 | 104.95 |
| NO2 | 30.72 | 116.50 |
| NO3 | 31.99 | 39.48 |
| NO4 | 30.03 | 29.35 |
| NO5 | 30.60 | 104.97 |
| SE1 | 32.20 | 44.70 |
| SE2 | 32.20 | 45.65 |
| SE3 | 32.63 | 77.15 |
| SE4 | 33.62 | 94.70 |
| FI | 36.28 | 90.49 |
| DK1 | 31.85 | 127.90 |
| DK2 | 33.83 | 123.21 |
| DE-LU | – | 139.19 |

**(b)**

| Pair | Shared border | Share (a) | Share (b) |
| --- | ---: | ---: | ---: |
| DK1-DE-LU | yes | – | 37.0 |
| NO1-NO2 | yes | 8.2 | 28.3 |
| NO1-NO3 | yes | 45.5 | 87.2 |
| NO1-NO5 | yes | 10.7 | 5.3 |
| NO1-SE2 | yes | 40.6 | 84.6 |
| NO1-SE3 | yes | 38.5 | 70.3 |
| NO2-NO4 | no | 63.8 | 96.0 |
| NO2-NO5 | yes | 11.3 | 32.4 |
| NO3-NO4 | yes | 41.0 | 39.4 |
| NO3-NO5 | yes | 46.9 | 86.6 |
| NO3-SE2 | yes | 22.6 | 40.3 |
| NO4-FI | yes | 66.1 | 77.6 |
| NO4-SE1 | yes | 49.1 | 57.8 |
| NO4-SE2 | yes | 49.1 | 57.8 |
| SE1-FI | yes | 32.7 | 52.8 |
| SE1-SE2 | yes | 0.0 | 2.2 |
| SE2-SE3 | yes | 4.5 | 35.3 |
| SE3-SE4 | yes | 10.2 | 29.1 |

**(c)**

| Pair | Threshold, EUR/MWh | P0 | P1 | P2 | P3 | P4 |
| --- | ---: | ---: | ---: | ---: | ---: | ---: |
| SE3-SE2 | 0.005 | 4.5 | 29.5 | 40.6 | 17.8 | 96.1 |
| SE3-SE2 | 0.1 | 4.4 | 29.1 | 40.5 | 17.7 | 91.0 |
| SE3-SE2 | 1 | 3.7 | 26.7 | 40.2 | 16.9 | 78.5 |
| SE3-SE2 | 5 | 2.3 | 21.9 | 38.5 | 14.5 | 66.5 |
| NO2-NO4 | 0.005 | 63.8 | 77.9 | 96.9 | 92.8 | 98.9 |
| NO2-NO4 | 0.1 | 62.3 | 76.3 | 96.5 | 92.5 | 98.7 |
| NO2-NO4 | 1 | 49.0 | 61.3 | 95.5 | 90.5 | 97.4 |
| NO2-NO4 | 5 | 15.7 | 27.9 | 93.8 | 83.0 | 94.5 |
| NO1-NO3 | 0.005 | 45.5 | 71.6 | 90.9 | 75.1 | 98.6 |
| NO1-NO3 | 0.1 | 44.2 | 69.7 | 90.5 | 74.3 | 97.5 |
| NO1-NO3 | 1 | 33.4 | 54.4 | 89.1 | 69.6 | 93.5 |
| NO1-NO3 | 5 | 12.7 | 23.9 | 84.3 | 52.5 | 85.3 |
| NO2-NO5 | 0.005 | 11.3 | 11.4 | 27.2 | 49.6 | 96.8 |
| NO2-NO5 | 0.1 | 10.7 | 11.1 | 27.0 | 49.5 | 94.9 |
| NO2-NO5 | 1 | 6.7 | 7.2 | 26.0 | 47.7 | 86.9 |
| NO2-NO5 | 5 | 0.7 | 3.9 | 23.3 | 42.1 | 65.0 |
| SE4-SE3 | 0.005 | 10.2 | 30.0 | 28.0 | 32.9 | 95.7 |
| SE4-SE3 | 0.1 | 10.1 | 29.8 | 27.9 | 32.8 | 87.2 |
| SE4-SE3 | 1 | 9.3 | 28.4 | 27.3 | 31.5 | 70.6 |
| SE4-SE3 | 5 | 6.5 | 24.0 | 25.1 | 27.2 | 55.4 |

Table S3: Forced SE3 nuclear outage events for which baseline hours allow a change in the SE3-SE2 gap to be computed, from ENTSO-E reactor- and generator-level unavailability reports.

| Event | Reactor | First affected hour (UTC) | Hours | MW lost | High gas | Crisis | Change in gap, EUR/MWh |
|---|---|---|---:|---:|---|---|---:|
| E001 | Ringhals 1 | 2015-01-03 23:00 | 19 | 439 | yes | no | 0.00 |
| E002 | Oskarshamn 3 | 2015-01-04 23:00 | 125 | 1,388 | yes | no | 1.14 |
| E003 | Ringhals 1 | 2015-01-11 23:00 | 24 | 878 | yes | no | −1.48 |
| E004 | Oskarshamn 3 | 2015-01-13 23:00 | 87 | 1,392 | yes | no | −0.55 |
| E005 | Ringhals 1 | 2015-02-28 23:00 | 36 | 439 | yes | no | 0.00 |
| E006 | Forsmark 1 | 2015-03-27 23:00 | 91 | 984 | yes | no | −0.33 |
| E007 | Ringhals 4 | 2015-04-09 22:00 | 51 | 933 | yes | no | 1.12 |
| E008 | Forsmark 1 | 2015-06-16 22:00 | 42 | 524 | no | no | 0.00 |
| E009 | Oskarshamn 3 | 2015-06-17 22:00 | 57 | 1,384 | no | no | 0.00 |
| E010 | Ringhals 3 | 2015-06-24 22:00 | 208 | 795 | no | no | 0.39 |
| E011 | Ringhals 1 | 2015-06-27 22:00 | 84 | 878 | no | no | 0.00 |
| E012 | Ringhals 3 | 2015-11-20 23:00 | 60 | 531 | no | no | 5.54 |
| E013 | Oskarshamn 3 | 2015-12-15 23:00 | 78 | 1,394 | no | no | 2.58 |
| E014 | Ringhals 1 | 2016-02-20 23:00 | 140 | 878 | no | no | −0.10 |
| E016 | Forsmark 2 | 2016-07-25 22:00 | 224 | 647 | no | no | 0.00 |
| E017 | Forsmark 3 | 2016-07-28 22:00 | 302 | 1,167 | no | no | 0.00 |
| E018 | Ringhals 4 | 2016-08-13 22:00 | 375 | 739 | no | no | −0.13 |
| E019 | Ringhals 1 | 2016-10-09 22:00 | 99 | 743 | no | no | 0.00 |
| E021 | Oskarshamn 3 | 2016-12-15 23:00 | 33 | 1,390 | no | no | 1.73 |
| E022 | Forsmark 1 | 2017-01-19 23:00 | 55 | 484 | no | no | 0.00 |
| E023 | Forsmark 1 | 2017-01-29 23:00 | 93 | 524 | no | no | 0.02 |
| E024 | Forsmark 3 | 2017-03-24 23:00 | 221 | 1,167 | no | no | 0.00 |
| E025 | Forsmark 3 | 2017-04-13 22:00 | 129 | 1,162 | no | no | 0.00 |
| E026 | Forsmark 3 | 2017-05-24 22:00 | 166 | 1,167 | no | no | −0.06 |
| E027 | Ringhals 3 | 2017-06-27 22:00 | 394 | 511 | no | no | 0.00 |
| E028 | Ringhals 3 | 2017-09-28 22:00 | 361 | 531 | no | no | 1.92 |
| E029 | Forsmark 3 | 2017-10-06 22:00 | 520 | 1,166 | no | no | 2.09 |
| E030 | Oskarshamn 3 | 2017-10-20 22:00 | 54 | 1,400 | no | no | 0.00 |
| E031 | Oskarshamn 3 | 2017-10-26 22:00 | 14 | 660 | no | no | 0.00 |
| E032 | Ringhals 4 | 2017-11-09 23:00 | 28 | 1,106 | no | no | 0.00 |
| E033 | Oskarshamn 3 | 2017-11-20 23:00 | 170 | 1,400 | no | no | −0.11 |
| E034 | Ringhals 1 | 2018-02-16 23:00 | 5 | 439 | no | no | 0.00 |
| E035 | Ringhals 1 | 2018-03-15 23:00 | 28 | 881 | no | no | 0.00 |
| E036 | Forsmark 1 | 2018-04-03 22:00 | 16 | 586 | no | no | 0.00 |
| E037 | Forsmark 3 | 2018-06-13 22:00 | 24 | 589 | yes | no | 0.00 |
| E038 | Ringhals 1 | 2018-06-26 22:00 | 21 | 439 | yes | no | 0.00 |
| E039 | Forsmark 3 | 2018-07-06 22:00 | 17 | 1,159 | yes | no | 0.00 |
| E040 | Ringhals 2 | 2018-07-31 22:00 | 68 | 904 | yes | no | 3.13 |
| E041 | Ringhals 1 | 2018-08-18 22:00 | 340 | 810 | yes | no | 0.51 |
| E042 | Forsmark 3 | 2018-09-22 22:00 | 175 | 1,159 | yes | no | 0.00 |
| E043 | Oskarshamn 3 | 2018-10-04 22:00 | 167 | 1,400 | yes | no | 0.00 |
| E044 | Ringhals 4 | 2018-11-30 23:00 | 56 | 708 | yes | no | −0.29 |
| E045 | Ringhals 2 | 2018-12-22 23:00 | 3,025 | 441 | yes | no | −0.06 |
| E049 | Forsmark 1 | 2019-07-04 22:00 | 19 | 438 | no | no | 0.00 |
| E050 | Forsmark 1 | 2019-07-21 22:00 | 73 | 988 | no | no | −0.15 |
| E051 | Ringhals 1 | 2019-08-26 22:00 | 57 | 531 | no | no | −0.74 |
| E052 | Forsmark 2 | 2019-11-02 23:00 | 388 | 560 | no | no | 0.71 |
| E053 | Forsmark 2 | 2019-12-03 23:00 | 304 | 612 | no | no | 0.50 |
| E054 | Ringhals 1 | 2020-02-15 23:00 | 86 | 881 | no | no | 2.44 |
| E055 | Ringhals 3 | 2020-02-15 23:00 | 252 | 1,063 | no | no | −0.17 |
| E056 | Oskarshamn 3 | 2020-02-20 23:00 | 85 | 660 | no | no | −2.06 |
| E057 | Ringhals 4 | 2020-06-17 22:00 | 412 | 569 | no | no | 13.67 |
| E058 | Forsmark 2 | 2020-06-21 22:00 | 66 | 688 | no | no | 13.86 |

*(continued)*

| Event | Reactor | First affected hour (UTC) | Hours | MW lost | High gas | Crisis | Change in gap, EUR/MWh |
|---|---|---|---:|---:|---|---|---:|
| E060 | Ringhals 1 | 2020-08-14 22:00 | 232 | 740 | no | no | −4.94 |
| E061 | Ringhals 3 | 2020-08-16 22:00 | 61 | 466 | no | no | −8.77 |
| E063 | Ringhals 4 | 2020-09-06 22:00 | 299 | 1,048 | no | no | 0.53 |
| E065 | Ringhals 4 | 2020-09-21 22:00 | 259 | 570 | no | no | 0.47 |
| E066 | Forsmark 1 | 2020-10-28 23:00 | 1,322 | 532 | no | no | 13.47 |
| E069 | Ringhals 4 | 2020-12-08 23:00 | 330 | 569 | no | no | 13.98 |
| E071 | Forsmark 1 | 2021-01-21 23:00 | 81 | 492 | no | no | −6.33 |
| E072 | Ringhals 4 | 2021-03-04 23:00 | 120 | 565 | no | no | 7.87 |
| E073 | Forsmark 2 | 2021-05-30 22:00 | 96 | 668 | yes | no | 0.41 |
| E074 | Forsmark 2 | 2021-08-23 22:00 | 88 | 1,112 | yes | yes | −1.34 |
| E075 | Ringhals 4 | 2021-09-10 22:00 | 117 | 677 | yes | yes | 17.20 |
| E076 | Forsmark 2 | 2021-10-02 22:00 | 11 | 1,118 | yes | yes | −4.85 |
| E077 | Ringhals 3 | 2021-12-30 23:00 | 35 | 1,063 | yes | yes | −91.87 |
| E078 | Ringhals 3 | 2022-01-02 23:00 | 27 | 531 | yes | yes | −46.63 |
| E079 | Ringhals 3 | 2022-01-07 23:00 | 82 | 1,052 | yes | yes | 63.50 |
| E080 | Oskarshamn 3 | 2022-02-19 23:00 | 177 | 1,395 | yes | yes | −25.49 |
| E081 | Forsmark 2 | 2022-04-10 22:00 | 2 | 653 | yes | yes | 0.00 |
| E082 | Forsmark 1 | 2022-06-01 22:00 | 831 | 598 | yes | yes | 24.36 |
| E083 | Oskarshamn 3 | 2022-07-20 22:00 | 4 | 1,400 | yes | yes | 0.00 |
| E084 | Oskarshamn 3 | 2022-12-10 23:00 | 160 | 1,400 | yes | yes | 60.05 |
| E085 | Forsmark 2 | 2023-02-18 23:00 | 3 | 653 | yes | yes | −6.79 |
| E086 | Oskarshamn 3 | 2023-03-04 23:00 | 143 | 1,397 | yes | yes | 24.38 |
| E087 | Ringhals 4 | 2023-04-03 22:00 | 16 | 584 | yes | yes | −2.15 |
| E088 | Ringhals 4 | 2023-04-06 22:00 | 6 | 574 | yes | yes | 0.00 |
| E089 | Forsmark 1 | 2023-04-26 22:00 | 8 | 926 | yes | yes | −0.20 |
| E090 | Forsmark 2 | 2023-05-28 22:00 | 139 | 879 | yes | yes | 11.32 |
| E091 | Forsmark 1 | 2023-05-30 22:00 | 27 | 468 | yes | yes | 19.20 |
| E092 | Forsmark 2 | 2023-07-25 22:00 | 948 | 628 | yes | yes | 8.57 |
| E093 | Oskarshamn 3 | 2023-08-25 22:00 | 121 | 1,258 | yes | yes | 31.71 |
| E094 | Forsmark 1 | 2023-09-07 22:00 | 33 | 973 | yes | yes | 37.83 |
| E095 | Ringhals 4 | 2023-09-29 22:00 | 61 | 434 | yes | yes | −1.04 |
| E096 | Ringhals 3 | 2023-10-20 22:00 | 8 | 1,063 | yes | yes | −1.37 |
| E097 | Forsmark 3 | 2023-11-25 23:00 | 39 | 1,172 | yes | yes | 59.12 |
| E098 | Ringhals 4 | 2023-11-29 23:00 | 99 | 1,134 | yes | yes | 46.85 |
| E099 | Ringhals 4 | 2023-12-07 23:00 | 6 | 565 | yes | yes | 0.00 |
| E100 | Forsmark 2 | 2023-12-30 23:00 | 963 | 697 | yes | yes | 8.15 |
| E102 | Forsmark 2 | 2024-03-01 23:00 | 69 | 1,121 | yes | no | −3.84 |
| E103 | Forsmark 3 | 2024-03-17 23:00 | 98 | 1,172 | yes | no | 11.37 |
| E104 | Forsmark 3 | 2024-06-14 22:00 | 240 | 1,123 | yes | no | −1.96 |
| E105 | Ringhals 4 | 2024-06-19 22:00 | 470 | 569 | yes | no | −0.09 |
| E106 | Forsmark 1 | 2024-10-04 22:00 | 18 | 464 | yes | no | 0.00 |

Table S4: Hourly regressions of SE3-SE2 outcomes on forced SE3 nuclear unavailability, per GW, with standard errors clustered by month of the sample and Newey-West standard errors.

| Block | Specification | Outcome | Regressor | Coef. | SE (month) | SE (NW) | Hours | Clusters |
|---|---|---|---|---:|---:|---:|---:|---:|
| Gap regressions | (1) | $\lvert$gap$\rvert$ SE3-SE2 | Forced GW | 1.61 | 3.36 | 2.87 | 85,918 | 118 |
| Gap regressions | (2) | $\lvert$gap$\rvert$ SE3-SE2 | Forced GW | 6.67 | 2.13 | 1.76 | 85,918 | 118 |
| Gap regressions | (3) | $\lvert$gap$\rvert$ SE3-SE2 | Forced GW | 5.91 | 1.78 | 1.49 | 85,918 | 118 |
| Gap regressions | (4) | $\lvert$gap$\rvert$ SE3-SE2 | Forced GW | 6.43 | 1.80 | 1.50 | 85,918 | 118 |
| Gap regressions | (4) | $\lvert$gap$\rvert$ SE3-SE2 | Planned GW | 2.74 | 1.46 | 1.02 | 85,918 | 118 |
| Gap regressions | (5) | $\lvert$gap$\rvert$ SE3-SE2 | Forced GW | 3.71 | 1.19 | 0.94 | 85,918 | 118 |
| Gap regressions | (5) | $\lvert$gap$\rvert$ SE3-SE2 | Forced GW x high gas | 6.06 | 3.53 | 3.00 | 85,918 | 118 |
| Gap regressions | (5) | $\lvert$gap$\rvert$ SE3-SE2 | Planned GW | 2.72 | 1.45 | 1.02 | 85,918 | 118 |
| Gap regressions | (6) | $\lvert$gap$\rvert$ SE3-SE2 | Forced GW | 17.95 | 14.43 | 11.74 | 33,503 | 46 |
| Gap regressions | (6) | $\lvert$gap$\rvert$ SE3-SE2 | Forced GW x high gas | −5.72 | 15.09 | 12.31 | 33,503 | 46 |
| Gap regressions | (6) | $\lvert$gap$\rvert$ SE3-SE2 | Planned GW | 7.14 | 4.67 | 3.19 | 33,503 | 46 |
| Outcomes of column (4) | (4) | $\lvert$gap$\rvert$ SE3-SE2 | Forced GW | 6.43 | 1.80 | 1.50 | 85,918 | 118 |
| Outcomes of column (4) | (4) | $\lvert$gap$\rvert$ SE3-SE2 | Planned GW | 2.74 | 1.46 | 1.02 | 85,918 | 118 |
| Outcomes of column (4) | (4) | Congested share | Forced GW | 8.46 | 1.56 | 1.48 | 85,918 | 118 |
| Outcomes of column (4) | (4) | Congested share | Planned GW | 5.14 | 0.93 | 0.74 | 85,918 | 118 |
| Outcomes of column (4) | (4) | SE3 price | Forced GW | 10.02 | 3.66 | 3.05 | 85,918 | 118 |
| Outcomes of column (4) | (4) | SE3 price | Planned GW | 5.02 | 1.54 | 1.12 | 85,918 | 118 |
| Outcomes of column (4) | (4) | SE2 price | Forced GW | 3.59 | 2.15 | 1.96 | 85,918 | 118 |
| Outcomes of column (4) | (4) | SE2 price | Planned GW | 2.28 | 0.88 | 0.64 | 85,918 | 118 |

*(continued)*

| Block | Specification | Outcome | Regressor | Coef. | SE (month) | SE (NW) | Hours | Clusters |
|---|---|---|---|---:|---:|---:|---:|---:|
| Placebo shifts | placebo: outages 7 days earlier | $\lvert$gap$\rvert$ SE3-SE2 | Forced GW | $-0.74$ | 1.08 | 1.01 | 85,918 | 118 |
| Placebo shifts | placebo: outages 7 days earlier | $\lvert$gap$\rvert$ SE3-SE2 | Planned GW | 2.30 | 1.46 | 1.02 | 85,918 | 118 |
| Placebo shifts | placebo: outages 7 days earlier | SE3 price | Forced GW | 0.47 | 2.63 | 2.01 | 85,918 | 118 |
| Placebo shifts | placebo: outages 7 days earlier | SE3 price | Planned GW | 4.39 | 1.48 | 1.08 | 85,918 | 118 |
| Placebo shifts | placebo: outages 7 days later | $\lvert$gap$\rvert$ SE3-SE2 | Forced GW | 1.68 | 0.94 | 0.97 | 85,750 | 118 |
| Placebo shifts | placebo: outages 7 days later | $\lvert$gap$\rvert$ SE3-SE2 | Planned GW | 2.34 | 1.45 | 1.02 | 85,750 | 118 |
| Placebo shifts | placebo: outages 7 days later | SE3 price | Forced GW | 0.32 | 1.88 | 1.97 | 85,750 | 118 |
| Placebo shifts | placebo: outages 7 days later | SE3 price | Planned GW | 4.38 | 1.47 | 1.07 | 85,750 | 118 |
| Solar control | column (4) + solar, from 2021-12 | $\lvert$gap$\rvert$ SE3-SE2 | Forced GW | 12.52 | 4.36 | 3.98 | 25,464 | 35 |
| Solar control | column (4) + solar, from 2021-12 | $\lvert$gap$\rvert$ SE3-SE2 | Planned GW | 9.52 | 6.35 | 4.21 | 25,464 | 35 |
| Solar control | column (4), same sample without solar | $\lvert$gap$\rvert$ SE3-SE2 | Forced GW | 12.53 | 4.32 | 3.99 | 25,487 | 35 |
| Solar control | column (4), same sample without solar | $\lvert$gap$\rvert$ SE3-SE2 | Planned GW | 9.27 | 6.35 | 4.19 | 25,487 | 35 |
| Comparison with Lundin (2026) | without SE3 solar | SE3 price | Forced GW | 19.27 | 8.56 | 7.20 | 35,016 | 49 |
| Comparison with Lundin (2026) | without SE3 solar | SE3 price | Planned GW | 9.03 | 5.08 | 3.32 | 35,016 | 49 |
| Comparison with Lundin (2026) | with SE3 solar | SE3 price | Forced GW | 18.96 | 9.05 | 7.66 | 26,977 | 38 |
| Comparison with Lundin (2026) | with SE3 solar | SE3 price | Planned GW | 10.93 | 6.80 | 4.35 | 26,977 | 38 |
| Link capacity and schedules | column (4) | offered SE2->SE3 capacity, MW | Forced GW | $-18.58$ | 40.72 | 33.55 | 85,392 | 118 |

*(continued)*

| Block | Specification | Outcome | Regressor | Coef. | SE (month) | SE (NW) | Hours | Clusters |
| --- | --- | --- | --- | ---: | ---: | ---: | ---: | ---: |
| Link capacity and schedules | column (4) | scheduled SE2->SE3 exchange, MW | Forced GW | 215.74 | 78.59 | 67.02 | 59,687 | 82 |
| Link capacity and schedules | column (4) | share of hours scheduled >= 95% of offered, pp | Forced GW | 12.08 | 2.09 | 1.93 | 59,233 | 82 |

Table S5: Daily event-time coefficients around the start of the 94 forced outage events, against the day before the start, for the SE3-SE2 congested share (percentage points) and for forced and planned SE3 unavailability (GW), with standard errors clustered by month of the sample.

| Day | Share, pp | Share SE | Forced, GW | Forced SE | Planned, GW | Planned SE |
|---|---:|---:|---:|---:|---:|---:|
| −7 | 2.19 | 1.96 | 0.01 | 0.04 | −0.07 | 0.06 |
| −6 | 0.87 | 1.65 | 0.02 | 0.03 | −0.11 | 0.06 |
| −5 | 2.47 | 2.05 | 0.04 | 0.03 | −0.09 | 0.06 |
| −4 | 4.36 | 2.18 | 0.03 | 0.03 | −0.12 | 0.06 |
| −3 | 3.80 | 2.19 | 0.01 | 0.03 | −0.15 | 0.07 |
| −2 | 0.99 | 2.12 | 0.00 | 0.03 | −0.22 | 0.07 |
| −1 | 0.00 | – | 0.00 | – | 0.00 | – |
| 0 | 4.63 | 1.93 | 0.81 | 0.04 | −0.27 | 0.08 |
| 1 | 10.26 | 2.77 | 0.75 | 0.05 | −0.25 | 0.08 |
| 2 | 7.06 | 2.38 | 0.65 | 0.05 | −0.20 | 0.09 |
| 3 | 4.13 | 2.20 | 0.56 | 0.06 | −0.18 | 0.09 |
| 4 | 4.82 | 2.21 | 0.44 | 0.06 | −0.12 | 0.08 |
| 5 | 3.77 | 2.29 | 0.32 | 0.06 | −0.11 | 0.09 |
| 6 | 1.68 | 2.43 | 0.26 | 0.05 | −0.08 | 0.09 |
| 7 | −0.64 | 2.61 | 0.19 | 0.04 | −0.09 | 0.08 |
| 8 | 0.00 | 2.45 | 0.11 | 0.04 | −0.05 | 0.07 |
| 9 | −2.62 | 1.70 | 0.11 | 0.04 | 0.02 | 0.06 |
| 10 | −0.78 | 1.66 | 0.07 | 0.03 | 0.06 | 0.06 |

Table S6: Congestion rent and the two margins in money. (a) Congestion rent by north-south border and period, in million EUR, with P0 from 2018. (b) Rent on SE2-SE3 and exposure of SE3 and NO2 load by period, actual and with the share, the gap in congested hours or both held at their P0 level, in million EUR and in % of the actual amount, as accounting rather than an effect of any shock. Exposure is what southern load pays above the northern price, at realised prices, and rent is a transfer to the TSOs.

**(a)**

| Border | P0 | P1 | P2 | P3 |
|---|---:|---:|---:|---:|
| SE2 to SE3 | 22 | 552 | 5,438 | 232 |
| SE1 to SE2 | 0 | 0 | 33 | 3 |
| NO1 to NO2 | 9 | 17 | 436 | 113 |
| NO5 to NO2 | 1 | 3 | 106 | 28 |
| NO3 to NO1 | 0 | 1 | 470 | 7 |
| NO3 to NO5 | 2 | 0 | 401 | 8 |
| NO4 to NO3 | 6 | 16 | 229 | 25 |

**(b)**

| | | Actual | Share as in P0 | | Gap as in P0 | | Both as in P0 | |
|---|---:|---:|---:|---:|---:|---:|---:|---:|
| Measure | Period | M EUR | M EUR | % | M EUR | % | M EUR | % |
| Rent, SE2-SE3 | P1 | 552 | 84 | 15.2 | 191 | 34.6 | 29 | 5.3 |
| Rent, SE2-SE3 | P2 | 5,438 | 601 | 11.1 | 346 | 6.4 | 38 | 0.7 |
| Rent, SE2-SE3 | P3 | 232 | 56 | 24.0 | 53 | 23.0 | 13 | 5.5 |
| Exposure, SE3-SE2 | P1 | 1,031 | 156 | 15.1 | 554 | 53.7 | 84 | 8.1 |
| Exposure, SE3-SE2 | P2 | 9,155 | 1,004 | 11.0 | 903 | 9.9 | 99 | 1.1 |
| Exposure, SE3-SE2 | P3 | 420 | 99 | 23.6 | 151 | 35.9 | 35 | 8.5 |
| Exposure, NO2-NO4 | P1 | 405 | 345 | 85.1 | 143 | 35.2 | 121 | 30.0 |
| Exposure, NO2-NO4 | P2 | 9,242 | 3,860 | 41.8 | 318 | 3.4 | 133 | 1.4 |
| Exposure, NO2-NO4 | P3 | 681 | 324 | 47.6 | 96 | 14.2 | 46 | 6.7 |

Table S7: Moment check of the outage effects (Section S1.6). Estimated effect on the mean gap minus the effect predicted from the share effect and the moments, in EUR/MWh per GW. Month-clustered standard errors in parentheses, wild cluster bootstrap $p$-values in brackets.

| | Pooled | P0 | P1 | P2 | P3 |
|---|---|---|---|---|---|
| Share $s$ | 0.200 | 0.044 | 0.295 | 0.406 | 0.189 |
| $m_c$, EUR/MWh | 58.8 | 9.7 | 17.9 | 97.1 | 26.8 |
| Distribution-free $J$ | 1.46 (1.43) | 0.91 (0.73) | 5.44 (1.22) | −0.16 (5.56) | −1.49 (1.59) |
| | [0.41] | [0.21] | [0.01] | [0.99] | [0.41] |
| Normal | 0.07 (1.42) | 0.87 (0.73) | 4.82 (1.13) | −9.03 (6.40) | −1.86 (1.80) |
| | [0.98] | [0.23] | [0.01] | [0.24] | [0.38] |
| Normal by month | 0.25 (1.42) | 0.86 (0.73) | 4.83 (1.13) | −9.86 (6.50) | −1.85 (1.80) |
| | [0.93] | [0.23] | [0.01] | [0.21] | [0.38] |
| Normal by month, | 1.35 (1.43) | 0.85 (0.73) | 3.85 (1.04) | −4.35 (5.91) | −1.65 (1.67) |
| regression weights | [0.46] | [0.24] | [0.02] | [0.56] | [0.39] |


\end{document}